\documentclass{aa}  

\usepackage{graphicx}
\usepackage{txfonts}
\usepackage{subcaption}         
\usepackage{lscape}
\usepackage{placeins}
\usepackage[colorlinks=true, allcolors=blue]{hyperref}

\begin{document}

   \title{Bridging Imaging and Spectroscopy: A Probabilistic Multi-Modal Framework for Galaxy Property Inference}
   \titlerunning{Multi-modal analysis of photometry and spectroscopy with variational auto-encoders}

   \author{Kirill A. Grishin\inst{1, 2}
        \and C\'ecile Roucelle\inst{1}
        \and \'Eric Aubourg\inst{3}
        \and Alexandre Boucaud\inst{1}
        \and Cyrille Rosset\inst{1}
        \and Michel Aguena\inst{4,5}
        \and Biswajit Biswas\inst{6}
        \and the LSST Dark Energy Science Collaboration
        }

   \institute{Université Paris Cité, CNRS, AstroParticule et Cosmologie, F-75013 Paris, France
            \and
            Observatoire de Paris, LUX, CNRS, PSL University, F-75014 Paris, France
            \and
            Université Paris Cité, CNRS, CEA, AstroParticule et Cosmologie, F-75013 Paris, France
            \and
            INAF-Osservatorio Astronomico di Trieste, via G. B. Tiepolo 11, I-34143 Trieste, Italy
            \and
            Laborat\'orio Interinstitucional de e-Astronomia - LIneA, Av. Pastor Martin Luther King Jr, 126 Del Castilho, Nova Am\'erica Offices, Torre 3000/sala 817 CEP: 20765-000, Brazil
            \and
            Argonne National Laboratory, 9700 South Cass Avenue, Lemont, IL 60439, USA
            }

   \date{Received September 30, 20XX}
 
  \abstract{
Recent advances in wide-area astronomical imaging surveys, such as DES, HSC-SSP, KiDS, and the current LSST, have enabled systematic cosmological studies based on large samples of galaxies and their observed properties. At the same time, ongoing and planned spectroscopic surveys, including DESI, 4MOST, and MOONS, are providing extensive redshift measurements. These datasets, when used alone, already allow detailed studies of the large-scale matter distribution in the Universe and improve constraints on cosmological parameters. Combining photometric and spectroscopic information has the potential to significantly strengthen cosmological analyses, but remains methodologically challenging due to the heterogeneous nature and differing statistical properties of the data. In this work, we present a multi-modal framework for the joint analysis of spectroscopic and photometric datasets. Our approach maps both data types into a shared latent space that can be used to infer galaxy properties. Specifically, we use variational autoencoders to construct a latent space based on spectral templates corresponding to different star-formation histories, and design encoders and decoders to transform photometric observations into this space and extract constraints on stellar population parameters. After the training on  mock data only, we validated our method using photometric data from the HSC-SSP survey combined with spectroscopic redshift measurements from the DESI survey. Our results demonstrate that a latent space informed by spectroscopy enables precise analysis of photometric data, even with smaller neural networks, highlighting the crucial role of the spectroscopic modality in the construction of the latent space.
}

   \maketitle

\nolinenumbers

\section{Introduction}

Over the past decades, large-scale surveys have become the primary source of information about the late-time Universe. Photometric surveys such as the Two Micron All-Sky Survey~\citep[2MASS;][]{2006AJ....131.1163S}, the Sloan Digital Sky Survey~\citep[SDSS:][]{2000AJ....120.1579Y}, the Kilo-Degree Survey~\citep[KiDS;][]{2013ExA....35...25D}, the Dark Energy Survey~\citep[DES;][]{2016MNRAS.460.1270D}, and the Hyper Suprime-Cam Subaru Strategic Program~\citep[HSC-SSP;][]{2018PASJ...70S...8A} have provided deep and wide observations of the extragalactic sky. Spectroscopic surveys, including the SDSS spectroscopic program, the Baryon Oscillation Spectroscopic Survey~\citep[BOSS/eBOSS;][]{2013AJ....145...10D}, and the ongoing Dark Energy Spectroscopic Instrument~\citep[DESI;][]{2016arXiv161100036D}, have complemented these data with precise measurements of galaxy redshifts and physical properties. Together, these surveys have transformed studies of galaxy evolution, large-scale structure formation, and the nature of dark matter and dark energy, bringing these fields to an unprecedented level of precision~\citep{2013FrPhy...8..828L}.

In the 2020s the situation with large-scale surveys has changed dramatically. The Legacy Survey of Space and Time~\citep[LSST;][]{2009arXiv0912.0201L}, conducted at the Vera C. Rubin Observatory, which  has recently begun operations, will deliver imaging data covering approximately two-thirds of the sky at unprecedented depth. This dataset will enable statistical cosmological analyses based on galaxy properties, providing powerful constraints on the distribution of dark matter and the growth of cosmic structure across different cosmological epochs~\citep{2019ApJS..242....2C, 2022MNRAS.513.1210M, 2022ApJS..259...58L}.

At the same time, other recently launched and ongoing photometric or spectroscopic surveys are playing an important role in advancing our understanding of galaxy evolution and cosmology. The Euclid satellite~\citep{2011arXiv1110.3193L}, operating in the near-infrared and optical, together with the ongoing Dark Energy Spectroscopic Instrument (DESI) and upcoming 4-metre Multi-Object Spectroscopic Telescope~\citep[4MOST;][]{2019Msngr.175....3D} and Multi-Object Optical and Near-infrared Spectrograph~\citep[MOONS;][]{2020Msngr.180...10C} surveys, are key contributors in this effort.

These surveys explore the Universe in different observational regimes. The LSST will, over its ten-year duration, deliver deep optical imaging across a large fraction of the sky, with angular resolution limited by atmospheric seeing. In contrast, Euclid will provide diffraction-limited imaging in a wide visible and near-infrared bands and slit-less spectroscopy in the near-infrared. This capability will allow it to probe higher redshifts than LSST, although with the different selection effects due to different wavelength range. Meanwhile, DESI will measure optical spectroscopic redshifts for more than 36-40 million galaxies. However, its target selection strategy introduces selection effects as different galaxy tracers dominate at different redshifts, and therefore at different cosmic epochs.

Individually, each of these surveys will deliver revolutionary results in cosmology, extragalactic astronomy, transient studies, and related fields. Moreover, because they operate in fundamentally different observational domains, the information provided by each survey is complementary. This complementarity opens the possibility of joint analyses that can substantially improve the robustness, reliability, and precision of scientific results. At the same time, combining heterogeneous datasets is challenging, as all data types must be treated within a unified and self-consistent framework~\citep{2017ApJS..233...21R, 2020arXiv200810663C, 2021MNRAS.507.1514E}.

The task of homogenizing datasets of different types (i.e., modalities), such as imaging data from LSST, near-infrared imaging and spectroscopy from Euclid, and spectroscopic measurements from DESI, can be addressed within a multi-modal analysis framework, which has been successfully used for many surveys in the past resulting in value-added catalogs (VACs), e.g.~\citet{2017ApJS..228...14C, 2024A&A...691A.308S, 2025arXiv250707093S}. In this context, modalities may include images, integrated photometric measurements, spectra, and other observational representations of the same astrophysical object.

The core idea of multi-modal analysis is to combine, for a given object, information from multiple data modalities in order to enhance its representation, which would allow to extract more comprehensive knowledge than from any single modality alone. This requires an efficient and compact data representation, significantly lower in dimensionality than the original input vectors, while preserving the most informative and physically meaningful features of the objects under study. This representation is usually referred to as a representation in a ``latent space''. 

Historically, autoencoders~\citep[AE,][]{2006Sci...313..504H} were among the first neural network architectures specifically designed to learn compact data representations. This architecture consists of two main components: an encoder and a decoder. The encoder transforms the high-dimensional input data vector into a lower-dimensional representation. The set of all possible encoded vectors defines the latent space, or space of hidden variables. However, in a classical AE architecture the  distributions of the latent space vectors for large possibilities of the input datasets are not controlled in the training process leading to complexity in the latent space, caused by, e.g. degeneracies and multiple folds in it, preventing reliable inference or generation of data from it.

This issue is addressed in the architecture of the variational autoencoder~\citep[VAE;][]{2013arXiv1312.6114K}, where the input data are mapped not to a single latent vector but to a distribution of vectors in the latent space. In principle, these distributions can take complex shapes. To simplify computations, VAEs assume  that the latent distributions are multivariate, uncorrelated normal distributions. This simplification does not compromise the generality of the latent representation, provided that the latent space has sufficient dimensionality and the encoder has enough layers to introduce non-linearity. In this way, the encoder can transform complex, non-linear input distributions into simpler, approximately normal distributions in the latent space, allowing to address problems related to probing non-gaussian distributions, which are also addressed by architectures like normalizing flows, which map non-gaussian distributions to the gaussian ones. For further computational efficiency, the VAE encoder does not sample the entire distribution directly. Instead, it outputs only two vectors with the information about the mean and standard deviation ($\mu$ and $\log\sigma^2$), which parameterize the normal distribution in the latent space.

VAE-based methods have been successfully applied to probabilistic analyses of astronomical data, particularly for addressing ill-posed problems. Examples include object deblending~\citep{2025A&A...700A.129B, 2021MNRAS.500..531A}, classification of objects based on time-series data~\citep{2022AJ....164..263M, 2022ApJ...932..118C} and imaging data~\citep{2021MNRAS.503.4446C, 2020arXiv201011194V}, anomaly detection in large astronomical datasets~\citep{2022ApJ...932..118C}, and dataset denoising~\citep{2023MNRAS.526.3037S}. 

In this work, we explore the application of multimodal analysis for the joint study of spectral and photometric datasets within a shared latent space using a VAE-based architecture. We consider the present study as an initial step toward developing a probabilistic framework for multimodal analysis capable of handling galaxy spectra and multi-band images obtained from different instruments. As a first step, we validate that the proposed architecture can learn spectral information and use it, together with broad-band photometric measurements, to constrain galaxy properties. For this validation, we use integrated broad-band photometry rather than imaging data. If the approach is successful on integrated photometric measurements, it can be extended to images without loss in  accuracy or generalization, since integrated photometry represents a subset of the information contained in the imaging modality. Such an approach could enable more accurate inference of galaxy properties by learning complex and potentially ambiguous correlations between, for example, galaxy morphology and stellar population characteristics. We also validate our approach on the real photometric data obtained with Hyper-Supreme Cam~\citep[HSC;][]{2018PASJ...70S...4A} at Subaru telescope. Throughout this paper, we adopt a Hubble constant of $H_0~=~70\, \mathrm{km\, s^{-1}\, Mpc^{-1}}$. All magnitudes are reported in the AB system~\citep{1983ApJ...266..713O}, and all quoted uncertainties correspond to the $1\sigma$ confidence level unless stated otherwise.

\section{Training dataset}
\label{sec:train_sample}

\begin{figure*}
    \centering
    \includegraphics[width=\hsize,trim={0 7mm 0 0},clip]{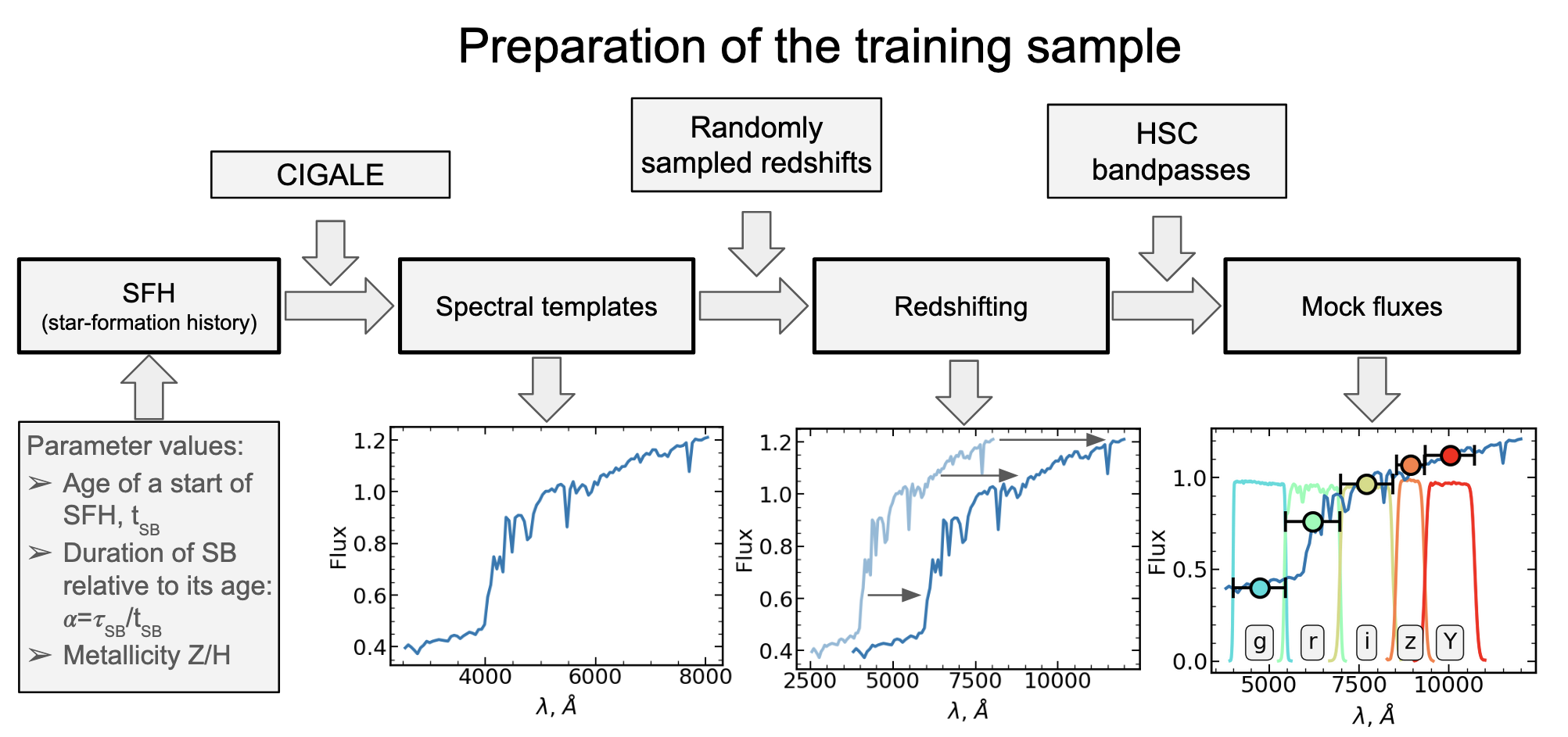}
    \caption{The diagram describing the steps of the training sample preparation from defining the grid of the stellar population parameters to the generation of the mock magnitudes. For each step we provide an example of the manipulations for the model with the following parameters: $z = 0.49$, $t_{SB} = 7.5$ Gyr, $\alpha = \tau_{SB} / t_{SB} = 1$, and $Z/H = 0.008$.
    }
    \label{fig:ds_exmpl_train}
\end{figure*}

Both colors and spectra of galaxies depend primarily on the star-formation history (SFH), therefore we build our training sample based on a set of various SFHs.
Our training sample consists of three modalities: (1) parameters describing the SFH and, therefore, stellar population properties, (2) corresponding low-resolution spectra generated for these parameters, and (3) mock photometric measurements in the HSC broad bands, computed from the generated spectra.

We generate template spectra using the CIGALE code~\citep{2019A&A...622A.103B}. For the star-formation history, we adopt an exponentially declining star-formation rate, implemented in CIGALE via the {\sc sfhdelayed} module. This SFH is parameterized by: (1) the age at the beginning of star formation, $t_{\rm SB}$, and (2) the $e$-folding timescale of the star-formation episode, $\tau_{\rm SB}$, which defines the duration of the star-forming event. Since we do not include a secondary (younger) starburst component, the burst mass fraction parameter ({\sc f\_burst}) was set to zero. For the initial mass function (IMF), we adopted the \citet{1955ApJ...121..161S} IMF.

Adopting this type of star-formation history allows us to model a wide variety of galaxy photometric properties in optical bands. Quiescent galaxies, typically elliptical systems with most of their star formation in the past, are well described by $\tau_{\rm SB} \ll t_{\rm SB}$, approximating an instantaneous starburst. Galaxies with ongoing star formation correspond to low $t_{\rm SB}$ and $\tau_{\rm SB} \approx t_{\rm SB}$, representing a more continuous star-formation episode. A common scenario, such as a disky galaxy with a quenched old bulge and ongoing star formation in the disk, can be modeled with larger $t_{\rm SB}$ and $\tau_{\rm SB}$ values, reflecting a superposition of young and old stellar populations. We decided not to include emission lines in the generated spectra because in broad-band photometry of the majority of these objects their contribution is small, so including them would not significantly improve performance and for our validation of the general performance of the architecture the presence of emission lines is not necessary. To properly capture the spectral energy distributions (SEDs) of star-forming galaxies.

To construct the training sample, we generate a parameter grid covering the following ranges: (1) the age of the starburst, $t_{\rm SB}$, sampled logarithmically from 60 Myr to 13 Gyr using 50 nodes; (2) the ratio between the starburst timescale and its age, $\alpha = \tau_{\rm SB} / t_{\rm SB}$, over $0.1 < \alpha < 10$ with 5 nodes; and (3) the metallicity, $Z/H$, covering $0.004 < Z/H < 0.05$ with 5 nodes. Here we choose only 5 nodes for the $\alpha$ given that even in the spectral data with high spectroscopic resolution and S/N the duration of the starburst can be only poorly constrained given all the degeneracies and one can only discriminate between $\alpha << 1$, $\alpha \sim 1$ and $\alpha >>1$ cases mostly thanks to the access to the $\alpha$-element abundances~\citep{2019arXiv190913460G, 2021NatAs...5.1308G}. The use of only 5 nodes for the metallicity here is motivated by the fact that broad-band photometry contains much less information about $Z/H$ and at best one can only discriminate between low-$Z/H$, normal $Z/H$ and high-$Z/H$ cases.

For each combination of SFH parameters, we generate low-resolution spectral models using CIGALE. Then, we redshift these spectra over the range $-0.1 < z < 1.5$, with redshift values sampled randomly. Here, we include a small fraction of negative $z$ values to account for the underestimation of the redshift PDF width (scatter) and potential biases in the PDF that may arise when sample values are absent on one side of the distribution. In fact here we use flat redshfit distribution $n(z)$ for the purpose of generalization and transferability since a more realistic one can introduce more biases when we, for example, transfer it from optical to near-IR and we aim to make it more independent of the selection function. After redshifting, we rebin the spectra to cover the wavelength range 3500–12000~\AA\ using 100 linearly spaced bins. Finally, for each generated spectrum we compute the photometric fluxes in the HSC broad bands. The corresponding filter transmission curves were obtained from the Spanish Virtual Observatory (SVO) Filter Profile Service\footnote{\url{https://svo2.cab.inta-csic.es/theory/fps/}}. Both the generated spectra and broad-band fluxes were normalized by their maximum values, producing input vectors with values scaled between 0 and 1.

This procedure resulted in a training sample of 100,000 records. Each record includes a rebinned spectrum with 100 elements each, the corresponding spectral energy distribution represented by broad-band photometric fluxes, and the associated parameters: three stellar population parameters and the redshift. In Fig.~\ref{fig:ds_exmpl_train} we demonstrate all steps of the production of the training dataset.

\section{Network architecture}
\label{sec:net_arch}
As we mentioned above, our network is based on the variational autoencoder (VAE) architecture. The main objective of the training is to ensure that the latent space captures the most informative features of the input dataset. The decoder serves as a validation mechanism by attempting to reconstruct the original data using only the latent vector. The similarity between the reconstructed output and the original input provides a direct measure of the autoencoder performance and of the quality of the learned representation.

More generally, the autoencoder framework can be interpreted as a nonlinear projection of the data onto a compact set of basis functions. Because the latent space encodes the most significant features, it can be directly used for extracting physically meaningful information about the studied objects.

A key factor in this process is the dimensionality of the latent space relative to the input size, which determines the level of compression. A poorly compressed latent space may indicate that the encoder has not effectively extracted the underlying structure of the data and instead relies on redundant or noise-driven features. This can reduce the ability of the model to generalize to unseen data and lead to unstable or less robust predictions. In contrary, in a case of a high degree of compression, the learned latent representation captures the essential information contained in the input data and can be used not only for reconstruction (e.g., reproducing an input spectrum) but also for inference of additional properties, such as structural characteristics (e.g. size, ellipticity, position angle) derived from imaging data.

\begin{figure*}
    \centering
    \includegraphics[width=0.85\hsize]{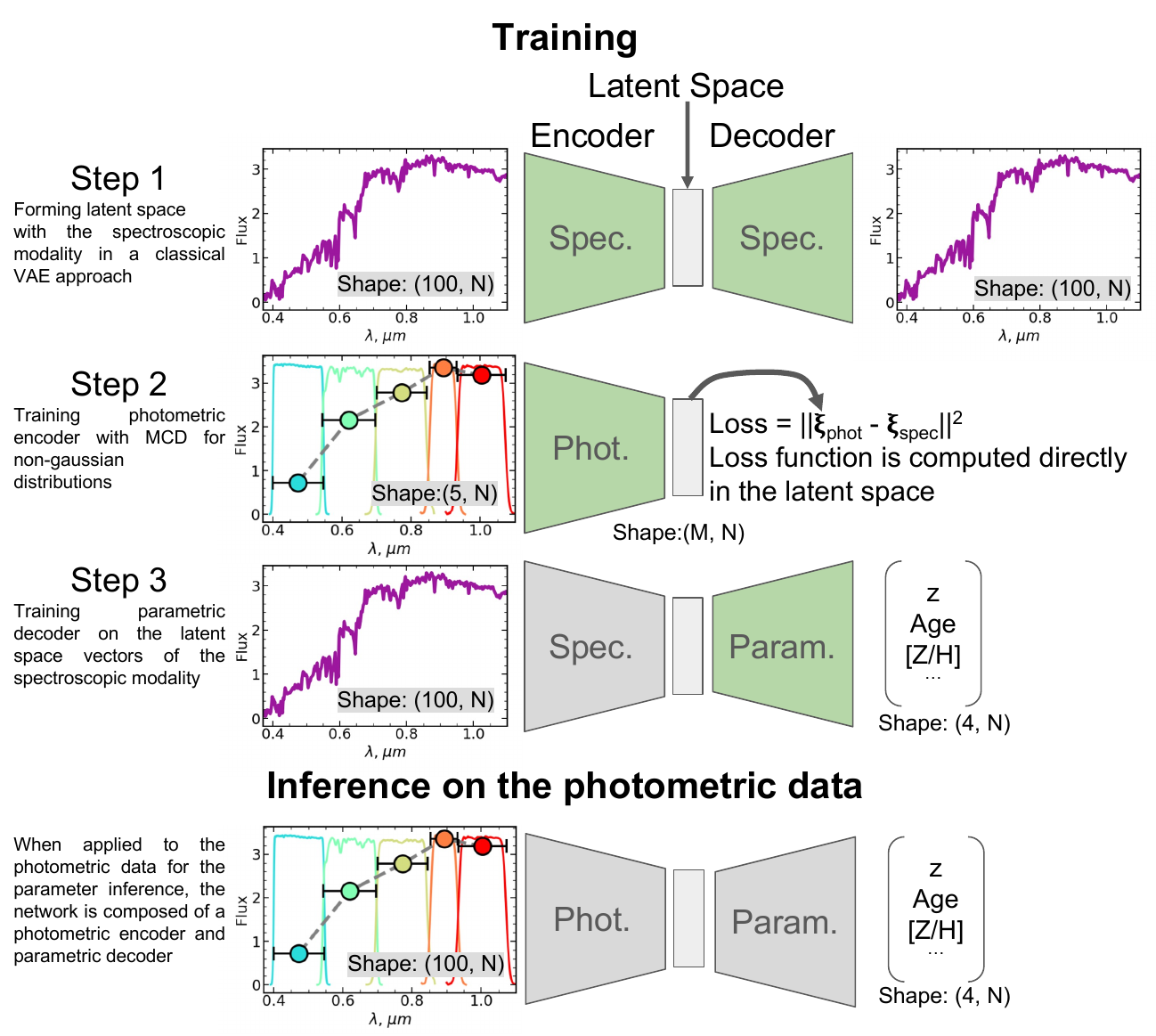}
    \caption{Schematic illustration of the training and inference procedures for the encoders and decoders of different modalities, together with the network configuration used during inference on the photometric dataset and shapes of the input and output vectors where $N$ is the number of records in the training set or batch and $M$ is the dimensionality of the latent space. At each stage, components shown in green indicate the parts being trained, while components shown in grey represent modules that were trained in previous steps and remain fixed during the current stage.}
    \label{fig:train_seq}
\end{figure*}

Our network, which schematics is given on Fig.~\ref{fig:train_seq}, consists of three main components: spectral, photometric, and parametric modules. In this study, we construct the latent space using the spectral modality, implemented in the spectral module, which forms the first part of our network. For this step, we adopt a classical VAE approach applied to the set of generated low-resolution spectral templates, with both encoder and decoder networks. The encoder consists of five dense layers with progressively decreasing sizes from 128 to 64 neurons. They map the input data into two vectors representing the mean and standard deviation of the latent variable distributions, each containing 8 elements, which is close the number of the real physical parameters describing stellar population properties. The layers alternate between sigmoid and ReLU activation functions. This combination effectively captures both smooth non-linearities and sharp changes. ReLU alone cannot model smooth transitions because it does not have continuous derivatives and introduces breaks. On the other hand, sigmoid alone cannot represent such breaks. The decoder is symmetric to the encoder, with dense layers of gradually increasing size, reconstructing the input spectra from the latent representation. In our network architecture we prefer dense layers to the convolutional ones since they allow to take into account features at all scales and they combine details at different scales at the same time, which is crucial for such continuous data as spectra. For such type of input data, in the same layer each element contains the information about the object as a whole. This might not be necessary for such modalities as images, where many pixels do not contain information about the object and where, hence, convolutional layers could be more efficient.

During the first stage of training with the spectral modality, the latent space is fully formed, and the information about the valuable spectral features is encoded in its elements. All other parts of the network subsequently either transform input information of different modalities into this latent space or extract relevant information from it, without modifying it. Using the VAE formalism, we also enforce the latent-space distributions to follow Gaussian shapes. As already mentioned above, this constraint does not limit the representation of the input data: given the encoder intrinsic flexibility, any non-Gaussian features of the input vectors can be transformed into Gaussian distributions in the latent space.
For the spectral module, the loss function is defined as the squared relative flux residual, $L =\sum (\delta F / F)^2$ which ensures accurate reconstruction of all spectral templates, even with a high dynamic range of flux values. In addition, we enforce the latent distributions to approximate a standard normal one, $N(0,1)$, by adding a Kullback–Leibler~\citep[KL;][]{KL51} divergence term to the loss function, weighted by  $\beta_{KL}$, a hyperparameter controlling the strength of this regularization during the training.

For the photometric module of our network, we use a network that transforms the input vector of photometric measurements into the latent space previously formed by the spectral modality. This network consists of four dense layers with sigmoid activation functions. No decoder is introduced in this module, because the photometric input can be reproduced through the existing spectral decoder, and the reconstructed spectra can then be converted into photometric values, given that they cover the full wavelength range of the HSC filter system, therefore the quality of the mapping into a latent space can be assessed directly in the latent space.

Unlike the spectral modality, however, the distributions of photometric data in the spectral latent space are not Gaussian. A single vector of photometric measurements may correspond to a complex latent-space distribution with multiple isolated peaks, because, within observational uncertainties, a single broad-band measurement can match a wide range of possible spectral templates. To address this, we use a Monte-Carlo dropout layer~\citep[MCD; ][]{2015arXiv150602142G} with a dropout rate of 0.1 during training, allowing the encoder to sample non-Gaussian distributions.

The situation with the photometric module is different and since it maps measurements into an already established latent space, no KL divergence term is used for regularization. At large scales, the latent space formed by spectra can have a complex structure with multiple folds: two latent space points that are far apart, when given as an input to the spectral decoder, may map to the similar reconstructed spectra. In such a situation usually there is only one vector in the latent space which has a substantial number of close neighbors, i.e. this area of the latent space is efficiently covered by the training sample, while other points are located very far from the training set points. This prevents efficient training of the photometric encoder in a configuration where loss function is computed based on the spectrum reconstructed from the latent space vector of the photometric input, as in this case only the similarity between decoded and true spectra serves as a metric of a goodness of the training. But at the same time this kind of metric does not not include any information about position in the latent space. Therefore the loss function computed in a such way would not include information about surrounding spectra in the latent space. In such strategy the reconstructed spectrum can be even close to the real one, but the distributions will be unrealistic given that the latent space around this point is not informed by the training sample. To mitigate this and ensure reliable latent-space mappings, we define the loss function for this second stage of training with photometric modality as the Euclidean distance between sampled latent vectors for the photometric ($\vec{\xi}_{phot}$) and spectroscopic ($\vec{\xi}_{spec}$) modalities: $L = \sum ||\vec{\xi}_{phot} - \vec{\xi}_{spec}||^2$.

The final component of our network, the parametric module, is designed solely to extract information about the stellar population and SFH parameters from the latent-space representation of the spectra. This module consists of five dense layers with sigmoid activation functions and operates in a decoding regime, transforming latent-space vectors into the parameter vectors described in Sec.~\ref{sec:train_sample}. For the loss function computation, we used mean squared error of the reconstructed parameters. In this computation, given the large dynamical range of $t_{SB}$ we used $\log_{10}(t_{SB})$.

\section{Network training}
\label{sec:train}

\subsection{The training process}

We did the network training on an NVIDIA GeForce~RTX~3090~Ti GPU. During training of the spectral VAE, we augmented the spectral dataset by adding 10 different realizations of Gaussian noise to each generated spectral template, corresponding to $\mathrm{S/N}=F/\sigma(F)=50$ per bin. The ground truth in the loss function remained the original, noise-free spectrum. This augmentation strategy enables the network to focus on physically meaningful spectral features and results in a more informative and robust latent space. The spectral module was trained for 150 epochs, and the final epoch was selected as the best-performing model.

For training of the spectroscopic modality, we used a batch size of 128, which was the maximum allowed by GPU memory constraints. For the spectroscopic modality, the KL regularization coefficient was set to $\beta_{KL} = 10^{-4}$, which we found to be an optimal compromise: sufficiently large to regularize the latent-space distributions, yet small enough to preserve sharp spectral features such as deep absorption lines.

The training order of the remaining modules is arbitrary, as they do not modify the latent space and are independent of each other. The photometric module consists only of an encoder, and, as described in Sec.~\ref{sec:net_arch}, its loss function is computed directly in the latent space. During the training of the photometric encoder we also added a Gaussian noise corresponding to $\sigma(F)/F = 0.001$, a typical value for HSC SSP. For the training of the parametric decoder, the spectral encoder was included but kept fixed (non-trainable). Both the photometric and parametric modules were trained for 150 epochs, with the final epoch adopted as the best-performing configuration.

\subsection{Performance on the mock sample}
\label{sec:perf_train}
As a result of the training procedure, we achieved high-quality reconstruction of the low-resolution galaxy spectra. The scatter of of the redshift estimates obtained by averaging the 10 inferred redshifts for each galaxy derived from the generated spectral templates is 0.036. At the same time, the same value for the mock photometric measurements is 0.052.

Throughout this paper, we use the redshift estimate as the primary metric for evaluating network performance. Among the inferred parameters, redshift can be measured with the highest statistical and systematic accuracy. Other parameters, such as the age of the starburst, its duration, and metallicity, are significantly more sensitive to systematic effects, including IMF variations, deviations of the SFH from the assumed exponentially declining form, variations in $\alpha$-abundances, and other modeling uncertainties. In addition, cosmology-driven analyses are primarily focused on redshift estimates rather than detailed stellar population properties. Given the complexities related to the stellar population properties we analyze and discuss general properties of the inferred values of these parameters in Appendix~\ref{sec:stpop}.

The redshift uncertainties obtained for the spectroscopic modality in the training data may appear relatively large, given that the input vectors correspond to a spectral resolution of $R = 50..150$, obtained as a result of the binning. Therefore, the dominant source of uncertainty arises from sampling: the bin size exceeds the intrinsic resolution of the spectral templates, so if a strong feature such as an absorption line do present in a spectrum, it will almost always present in a single spectral bin, which means that it can be located with the accuracy not better than the bin size. As a result, neighboring bins cannot be effectively combined to improve feature localization, since the sampling does not satisfy the Nyquist criterion.

\begin{figure}
    \centering
    \includegraphics[width=\hsize,trim={0 22mm 0 1.5cm},clip]{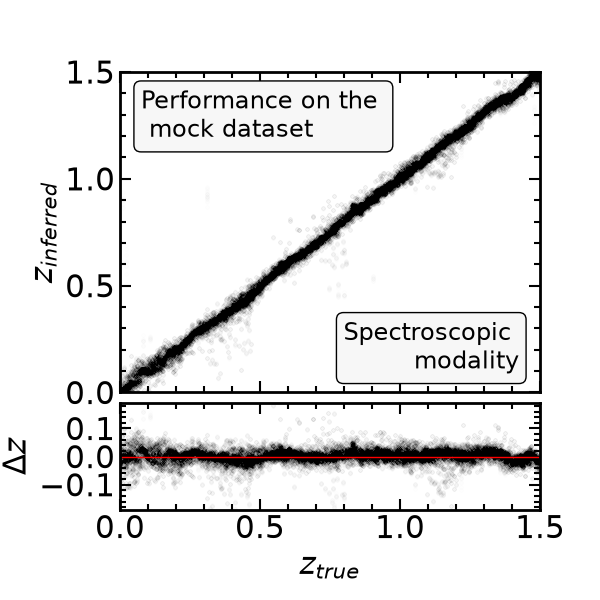}
    \includegraphics[width=\hsize,trim={0 5mm 0 1.5cm},clip]{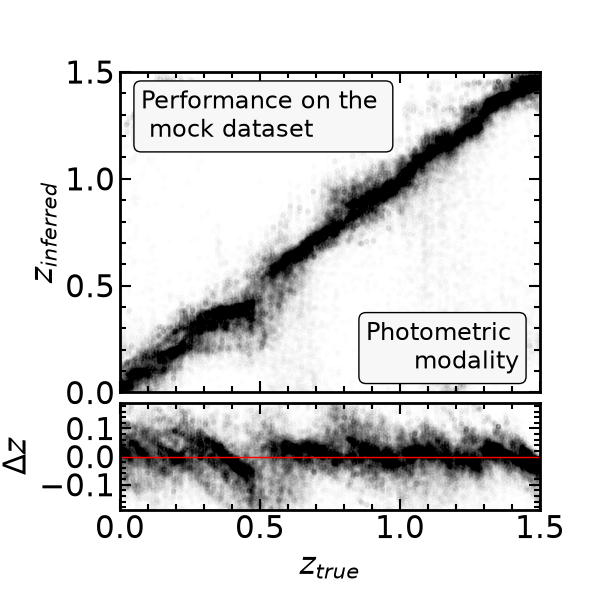}
    \caption{Results of the validation of the network performance for the redshift estimate: comparison between ground-truth values and galaxy redshifts inferred using the latent space representation derived from spectra (top panel) and from broad-band spectral energy distributions (bottom panel).}
    \label{fig:z_qual_train}
\end{figure}

Fig.~\ref{fig:z_qual_train} shows the performance of the trained network in parameter inference (here, redshift) for both spectroscopic and photometric modalities applied to the mock dataset, generated in the same way as the training dataset. As expected, the spectroscopic modality performs substantially better than the photometric one, reflecting its higher information content. Both modalities exhibit systematic variations in the mean residuals, visible as ``waves''. For the spectroscopic modality, these features have small amplitudes, while for the photometric modality they are more pronounced.

These wave-like residual patterns likely originate from shifts of prominent spectral features between neighboring vector elements. The key contributors are the Balmer break at $\sim3650\AA$/D4000 break. This region contains not only the break itself but also numerous high-order Balmer lines, making the spectral energy distribution less smooth than in other wavelength ranges. This effect produces noticeable artifacts in the redshift range $0.3 < z < 0.5$. However, when this method is applied to real observational data, systematic deviations in the inferred redshifts may arise. These deviations can be corrected by calibrating the photometric redshift estimates against a reference sample of galaxies with reliable spectroscopic redshifts. The resulting empiric calibration can then be applied to the inferred redshifts of the full galaxy sample, thereby reducing systematic biases and improving the accuracy of the redshift estimates.

\begin{figure*}
    \centering
    \includegraphics[width=0.90\hsize, trim={0 2.7cm 0 7mm},clip]{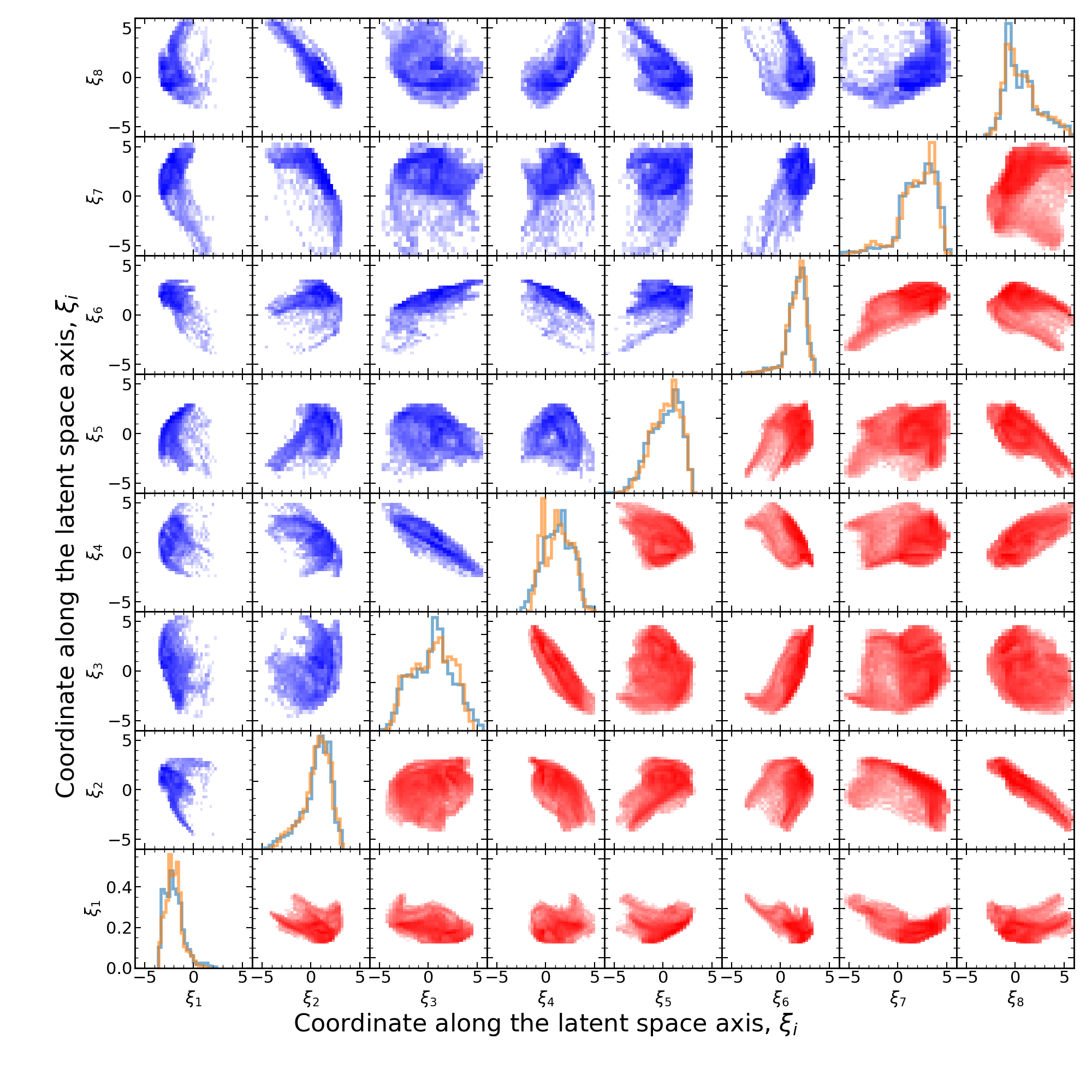}
    \caption{Latent space distributions for the training sample: spectroscopic modality shown in blue and photometric modality in red. The diagonal panels display the one-dimensional distributions for all eight latent space components. For each latent space coordinate pair, the corresponding two-dimensional distributions are arranged such that spectroscopic modality distributions are shown in the upper triangle (along the vertical direction), while photometric modality distributions are displayed in the lower triangle (along the horizontal direction). In the diagonal panels along the horizontal axis we plot one-dimensional distributions for both spectroscopic and photometric modalities. 2D distributions from different modalities for the same axes demonstrate a clear similarity which can be assessed by the symmetry of corresponding distributions along the diagonal line.}
    \label{fig:corner_train}
\end{figure*}

Fig.~\ref{fig:corner_train} shows the distributions of the latent-space representations for both spectroscopic and photometric modalities in the training dataset. The shapes of the photometric distributions closely match those of the spectroscopic ones. This indicates that the photometric encoder successfully maps photometric measurements into the latent space defined by the spectral modality. In this analysis the similarity of the latent space distributions for both modalities serves as a necessary (but not truly sufficient) condition for the correctness of the photometric encoder. This result is particularly important because, unlike the spectroscopic case, photometric latent distributions are not intrinsically Gaussian. We therefore conclude that the additional complexity is properly handled by the MCD-based sampling of the latent space. In Appendix~\ref{sec:ls_prox} we discuss in more details statistical properties of the latent space distributions for the spectroscopic and photometric modalities.

\section{Network performance analysis and validation on HSC and DESI}
In Sec.~\ref{sec:train}, we described the training procedure and evaluated the network performance using mock data. While these tests demonstrate the network behavior under controlled conditions, they do not necessarily reflect its performance on real observations. To assess its generalization to real data, we applied the trained network directly to observed photometric measurements without any additional training or fine-tuning. In this section, we present the results and evaluate the network performance on the real dataset.

\subsection{Validation sample}
We test our network using photometric measurements from the Hyper Suprime-Cam Subaru Strategic Program~\citep[HSC-SSP;][]{2018PASJ...70S...4A}. In terms of depth, filter coverage, and data reduction procedures, HSC-SSP is the closest publicly available analog to LSST.

The HSC-SSP filter set includes the $g$, $r$, $i$, $z$, and $y$ bands, closely matching the LSSTCam system, with the exception of the $u$ band. The absence of the $u$ band has limited impact on photometric redshift estimation, as it typically has lower sensitivity and lies blueward of the Balmer break for galaxies at $z > 0.04$. The achieved depth of the ``Wide'' layer of the HSC-SSP survey is 26.5, 26.1, 25.9, 25.1, and 24.4 in the $g$, $r$, $i$, $z$, and $y$ bands, respectively\footnote{\url{https://hsc.mtk.nao.ac.jp/ssp/survey/}}. These values are comparable to the expected depth after 5–7 years of LSST operations\footnote{\url{https://pstn-054.lsst.io/}}. In addition, the HSC-SSP data were processed using the \texttt{lsstpipe} pipeline~\citep{2019ASPC..523..521B}, which will also be used for LSST image reduction.

For our test sample, we selected a 120~deg$^2$ region from the HSC-SSP DR3 release~\citep{2022PASJ...74..247A}, covering $28^\circ < \mathrm{RA} < 40^\circ$ and $-7^\circ < \mathrm{Dec.} < 3^\circ$. This area has substantial overlap with DESI DR1 spectroscopic observations, which are required for validating our redshift estimates.

Objects within this region were selected using an SQL query submitted to the Catalog Archive Server (CAS), retrieving Kron magnitudes in all bands from the \texttt{pdr3\_wide.forced2} table. We used the forced-photometry table to ensure a complete set of measurements for all objects, avoiding the situation where object is excluded from the sample due to one of the bands below formal S/N criterion. At the same time, integrated photometric measurements are the least affected by systematic effects, as they are free from both aperture and PSF-related biases. This selection yielded a total sample of 43,491,027 objects.

In addition to photometric measurements, validation on real data requires reliable redshift values. They are typically obtained from spectroscopic observations, which provide substantially higher precision than estimates based solely on imaging data. For this purpose, we complemented the HSC-SSP DR3 photometric catalog with spectroscopic redshifts from DESI DR1. Although DESI DR1 fully covers the selected HSC-SSP region, its spectroscopic completeness in this area is not uniform.

The DESI sample comprises several survey components. The Bright Galaxy Survey~\citep[BGS;][]{2023AJ....165..253H} includes: (i) a bright sample (BGS Bright) with $r < 19.5$, intended to be fully observed by the end of the survey; (ii) a fainter sample with $19.5 < r < 20.175$ mag (BGS Faint); and (iii) a smaller subsample of low-redshift AGNs. The Luminous Red Galaxy survey~\citep[LRG;][]{2023AJ....165...58Z} targets photometrically selected red galaxies with high completeness. It primarily covers the redshift range $0.4 < z < 1.0$ and focuses on quiescent galaxies with little ongoing star formation and typically weak emission lines. The dominant component, the Emission Line Galaxy survey~\citep[ELG;][]{2023AJ....165..126R}, targets star-forming galaxies with strong emission lines, enabling secure redshift determination from spectra. This survey covers the approximate redshift range of $0.6 < z < 1.6$. The diversity of these DESI subsurveys, covering both star-forming and quiescent galaxies over a broad redshift range, enables comprehensive validation of our method across nearly all major galaxy populations.

To construct the parent DESI DR1 sample in the selected HSC-SSP region, we retrieved all DESI spectra in our area of interest using an ADQL query via the Table Access Protocol (TAP) to the \texttt{desi\_dr1} database within the DataLab Virtual Observatory service. This query returned 297,277 objects, of which 263,427 (89\%) have no redshift warning flag (\texttt{zwarn=0}), indicating high-quality redshift measurements. We cross-matched this spectroscopic sample of objects with \texttt{zwarn=0} with the full HSC-SSP photometric catalog using the best match with a radius of 3 arcsec, a typical radius used for the cross-match between spectroscopic and photometric surveys~\citep{2017ApJS..228...14C}. The resulting dataset contains 265,151 objects. This sample spans the redshift range $0 < z < 1.6$ (95\% percentile), to which we limit our analysis.

Extending the analysis to higher redshifts with DESI would be complicated by several factors: (1) the bluest prominent spectral features of both quiescent and star-forming galaxies shift beyond the DESI wavelength coverage; (2) DESI sensitivity typically does not allow reliable probing of the rest-frame UV continuum of star-forming galaxies; and (3) the fraction of AGNs increases substantially at $z > 2$, given stronger UV features, higher UV luminosities, and larger comoving volumes that boost number statistics. Modeling AGN properties from photometric data lies beyond the scope of this study and is not represented in our generated training sample.

\subsection{Role of the spectroscopic modality}

In this study, we primarily focus on the network performance for the photometric modality, while the spectroscopic modality plays a more technical role. Specifically, it is used to build the latent space and to provide the network with direct information about galaxy spectra. This is crucial when compared to a configuration trained only with photometric inputs and parameter outputs. In the latter case, the network would effectively attempt to learn correlations between the elements of the photometric input vector. Given the small number of elements in broad-band photometry, such training would lead to strong degeneracies and, consequently, less precise parameter estimates.

In Appendix~\ref{app:test_specmod}, we tested the direct training of the network configuration consisting of the photometric encoder and parametric decoder alone. This configuration resulted in substantially poorer performance and was not sufficiently reliable for parameter inference on real observations. These results therefore highlight the importance of including the spectroscopic modality for reliable galaxy parameter inference.

\subsection{Validation results}
\label{sec:val_general}
Fig.~\ref{fig:dz_z} presents the comparison between redshift estimates obtained with our network ($z_{phot}$, estimated in the same way as in Sec.~\ref{sec:perf_train}) and the corresponding spectroscopic measurements from DESI DR1 catalog, $z_{spec}$. Galaxies predominantly cluster around the relation $z_{phot} = z_{spec}$, with a roughly symmetric distribution of residuals. The apparent concentration of objects near $z_{phot} \approx 0.25$ is likely associated with the position of the Balmer break between the $g$ and $r$ bands, which enhances redshift sensitivity in this range.

\begin{figure}
    \centering
    \includegraphics[width=\hsize, trim=0cm 0.4cm 0 0.7cm, clip]{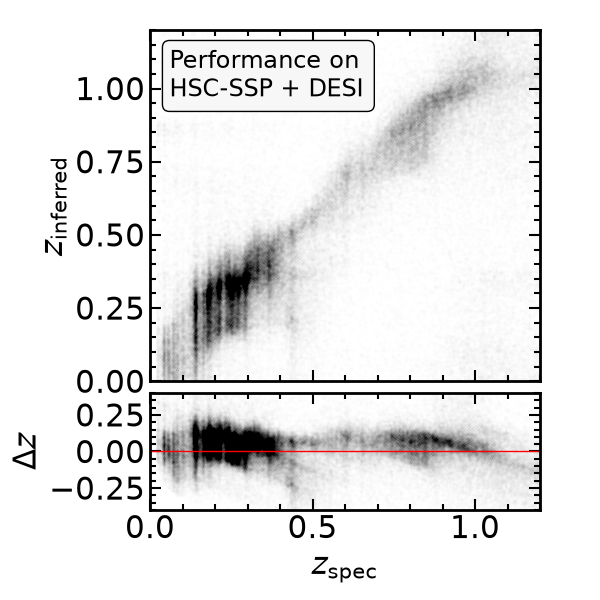}
    \caption{Validation of the network redshift estimates on the HSC-SSP photometric dataset. The figure shows a comparison between the spectroscopic redshifts from DESI DR1, $z_{\mathrm{true}}$, and the redshifts inferred from the latent-space representation derived solely from HSC-SSP photometry.}
    \label{fig:z_qual_hsc}
\end{figure}

To quantify the network performance on the HSC-SSP data, we compared the mean redshift derived from photometry with the spectroscopic redshift. In Fig.~\ref{fig:z_qual_hsc}, we show the difference between photometric and spectroscopic redshifts as a function of $z_{spec}$.

For a robust scatter estimate, we divided the sample into $N_{\rm bin} = 20$ bins spanning the redshift range $0 < z_{phot} < 1.4$. In each bin, we computed robust estimates of the mean, median, and standard deviation of the residuals $z_{phot} - z_{spec}$. To mitigate the impact of strong outliers, we applied sigma clipping with a $2.5\sigma$ threshold with the respected to the mean over ten iterations. Using this approach, we obtained a redshift scatter increasing monotonically from 0.05 to 0.10 with redshift. Over the full range $0 < z_{phot} < 1.40$, the weighted mean value of the scatter is 

\begin{equation}
\left\langle \sigma_z / (1+z) \right\rangle = \frac{1}{N} \sum_{i=1}^{N_{\rm bin}}\frac{n_i\,\sigma_{z,i}}{1+\langle z_{phot} \rangle_i}
\end{equation}

where the weighting is performed by the number of galaxies $n_i$ in each bin. For each bin standard deviation $\sigma_{z,i}$ of the residuals and mean redshift values $\langle z \rangle$ are calculated. With $N$ we denote a total number of galaxies.

The estimated bias does not exceed $\Delta z = 0.05$, remaining below the $1\sigma$ level. This residual bias may arise from several sources, including small discrepancies in filter transmission curves or systematic effects related to atmospheric absorption.

\begin{figure}
    \centering
    \includegraphics[width=0.90\hsize,trim={0 8mm 0 0},clip]{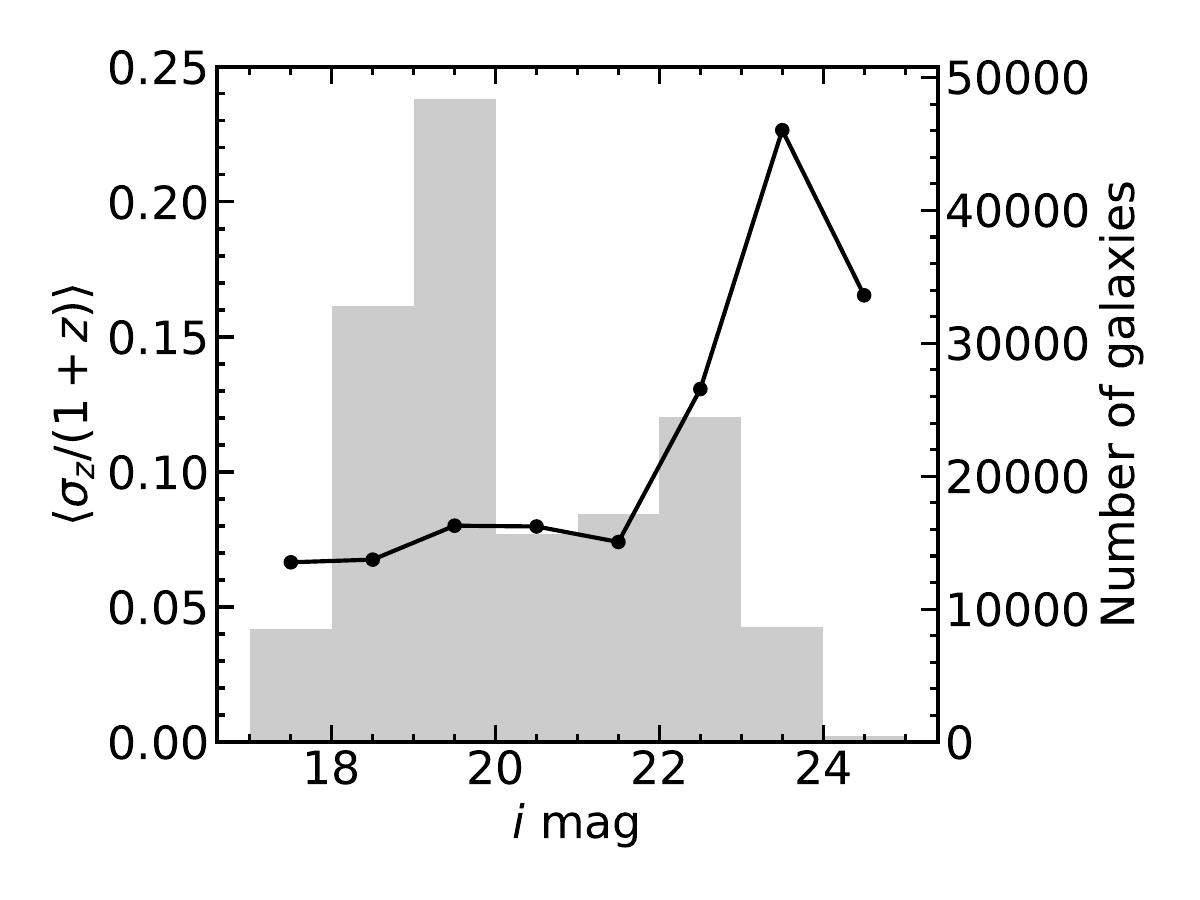}
    \caption{Weighted scatter $\left\langle \sigma_z / (1+z) \right\rangle$ of the inferred redshift (relative to spectroscopic measurements) as a function of $i$-band magnitude, shown in black line and referenced to the left y-axis. The total number of galaxies in each magnitude bin is shown in grey and referenced to the right y-axis. 
    }
    \label{fig:dz_imag}
\end{figure}

Fig.~\ref{fig:dz_imag} shows the weighted mean scatter of the derived redshifts as a function of the total magnitude in the $i$ band. The scatter increases smoothly from 0.04 to 0.09 over the magnitude range $17 < i < 23$. For fainter objects with $23 < i < 24$, the scatter rises sharply to 0.10--0.20. These latter bins correspond to the faintest galaxies observed in HSC-SSP and in DESI. Due to the low S/N of DESI spectra in this regime, spectroscopic redshift estimates may be more sensitive to biases and catastrophic template mismatches, which in turn increase the apparent scatter of the photometric redshifts. An additional factor contributing to the larger scatter in these bins is the substantially smaller number of galaxies, which amplifies the influence of potential biases, including contamination by AGNs.

\subsection{Impact of galaxy stellar population}

The accuracy of the redshift estimates depends strongly on the shape of the spectral energy distribution of a galaxy. Quiescent galaxies, on average, have more precise photometry-based redshift estimates than star-forming ones. The reason is the presence of prominent spectral features and their stability across the class. In quiescent galaxies, the most important feature is the D4000 break in the blue part of the spectrum. Other parts of the spectrum also contain features that restrict the colors to a relatively narrow range; for example, the scatter in the $g - r$ color for the red sequence galaxies is only 0.045 mag~\citep{2017ApJS..228...14C}. Moreover, the effect of stellar populations, which introduces a strong dependence of color on metallicity, is partially compensated by the tight correlation between metallicity and stellar mass, for which the absolute magnitude can serve as a proxy. These properties have led to the use of quiescent (red-sequence) galaxies for galaxy cluster detection and precise cluster redshift estimation~\citep{2014ApJ...785..104R}.

In contrast, star-forming galaxies exhibit a more complex case. The contribution of stellar populations formed at different epochs varies significantly, producing a broader range of possible optical colors at a given redshift and, consequently, larger uncertainties in the redshift estimates.

To assess the performance of our network for different galaxy types, we divided the sample into red quiescent galaxies and star-forming ones. For this classification, we used empirical red-sequence relations from~\citet{2017ApJS..228...14C}, derived from the SDSS galaxy sample, which provide rest-frame $g-r$ colors. To estimate $g-r$ given the redshift and observed $r$-band magnitude, we applied empirical $k$-corrections for $g$ and $r$ derived for SDSS galaxies~\citep{2010MNRAS.405.1409C}. These relations are valid up to $z < 0.5$, which defines the redshift range of our analysis.

Using these prescriptions, for each galaxy we calculated the expected red-sequence color $(g - r)_0$ at the corresponding redshift and $r$-band magnitude. We classified a galaxy as red if its observed color satisfied $(g - r) > (g - r)_0 - 0.13$, i.e., it was not more than $3\sigma$ bluer than the red sequence. For both subsamples, we repeated the same procedure for calculating the scatter and bias of the derived redshift as described in Sec.~\ref{sec:val_general}.

\begin{figure}
    \centering
    \includegraphics[width=\hsize]{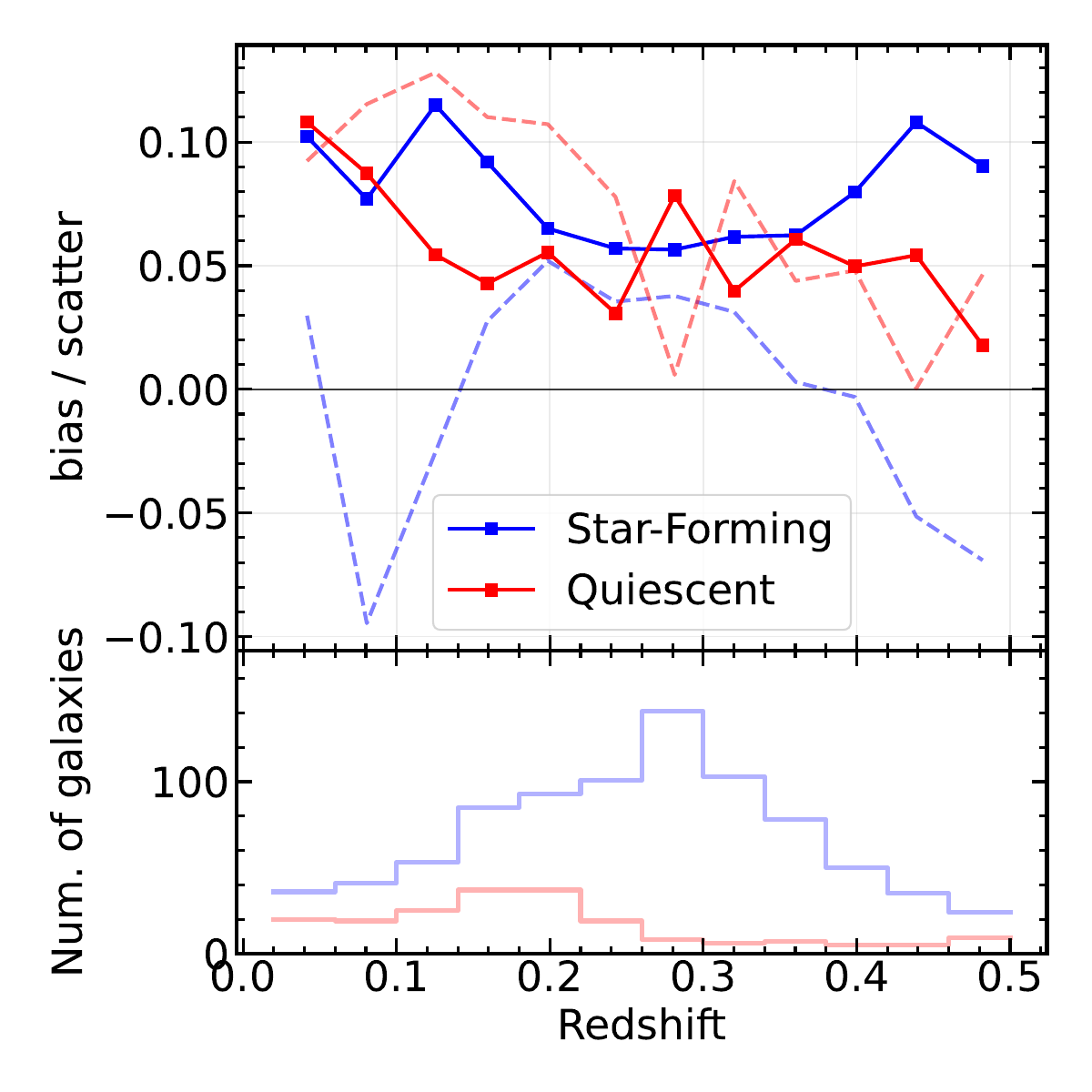}
    \caption{Top panel: Mean scatter (standard deviation, $\sigma$, solid lines) and bias (dashed lines) of redshift estimates in bins of $z_{spec}$ from $0 < z < 0.5$ for quiescent galaxies (red) and star-forming galaxies (blue). Bottom panel: the number of galaxies in each bin for both samples (right y-axis).}
    \label{fig:dz_rb}
\end{figure}

On Fig.~\ref{fig:dz_rb} we present the results of this validation. Quiescent galaxies exhibit a lower scatter compared to star-forming galaxies: the scatter decreases from 0.07 to 0.04 in the redshift range $0.1 < z < 0.2$ and remains approximately constant up to $z < 0.5$. Star-forming galaxies show a similar trend at $0 < z < 0.2$, but for $z > 0.3$ their mean redshift uncertainty increases. The presence of the noticeable biases for both types can be a result of small discrepancies between measured and real transmission curves.

At the same time the strong dependence of the bias on galaxy type, which can be observed as its different behavior for star-forming and quiescent galaxies on Fig.~\ref{fig:dz_rb}, may reflect a correlation with galaxy color. In the context of our architecture, this could be related to small discrepancies between the assumed and actual transmission curves of the HSC bands. Similar effects have been observed in other surveys~\citep{2023PASP..135h4102T}, such as the DES~\citep{2016MNRAS.460.1270D}, the DECam Local Volume Exploration Survey~\citep[DELVE; ][]{2021ApJS..256....2D}, and the DESI Legacy Imaging Surveys~\citep[Legacy Survey;][]{2019AJ....157..168D}.

\subsection{Validation of the inferred probability distributions}
The validation of the derived probability distributions, rather than only the mean redshift estimates, is a more complex task due to the absence of true probability distributions for the photometric measurements. Even a high-quality spectroscopic sample that is complete down to some magnitude limit cannot fully provide realistic distributions because of the complexities in the star-formation histories (SFHs) used to generate the training dataset. In principle, one could attempt to construct the true probability distributions of redshift using a fully complete spectroscopic sample, but this approach is first of all quite unrealistic and still does not guarantee accurate reconstruction outside the spectroscopic parameter space, e.g., at higher redshifts, for fainter or less luminous galaxies, or for filter sets extending beyond the wavelength coverage of the spectroscopy.

Given these limitations, for our approach, training on generated template sets and validating on real measurements, the network performance in reconstructing probability distributions can only be assessed locally. Therefore, we aim to ensure that the true redshift has a sufficiently high probability density in the inferred distribution. Despite being a localized metric, this approach allows us to distinguish two situations that would otherwise be mixed if one considered only the difference between a single sampled value (or mean value) and the true value from spectroscopy: 1) A wide distribution with relatively high probability density at the true redshift. 2) A narrow distribution significantly biased relative to the true redshift. In probabilistic analyses, including cosmological studies, the first scenario is acceptable because the inferred distribution does not exclude the true redshift, whereas the second scenario is less desirable as it effectively rules out the true value.

The VAE framework does not directly output parameter distributions; it only employs distributions in the latent space. In our network architecture, latent-space distributions are Gaussian for the spectroscopic modality but non-Gaussian for photometric inputs. Directly comparing derived redshift distributions in latent space is ill-posed, as it requires transforming redshift measurements into the latent space. Therefore, the only feasible approach is to sample the distribution of parameter values from the latent-space representation and evaluate how closely these samples correspond to the true values.

In our analysis, we select the sampled point closest to the true redshift. These “top-closest” samples are then used for statistical evaluation of the network performance, for example by computing the standard deviation. Metrics can be analyzed as a function of the number of sampled points, $k$. For well-centered distributions, statistical metrics showing the scatter, e.g. $\sigma$, should decrease rapidly with increasing $k$, especially for low $k$, while off-centered distributions produce smaller changes in the metrics as $k$ increases. We discuss it in more details in Appendix~\ref{app:distr_val}.

Fig.~\ref{fig:dz_k} shows the weighted scatter, $\left\langle \sigma_z / (1+z) \right\rangle$, as a function of the number of sampled points. Increasing from a single sample to 10 sampled points reduces the scatter by a factor of three, effectively ruling out the possibility of severely biased distributions. To provide a quantitative assessment of the reconstruction quality, we modeled the expected $\sigma(k)$ behavior assuming Gaussian probability distributions for the inferred parameters.

Although the actual inferred distributions are not Gaussian, this simple model provides a rough estimate of overall performance and allows identification of severe problems if present. The best-fit parameters from this modeling are $\mu = 0.090$ and $\sigma = 0.056$. The estimate of $\sigma$ is close to the scatter obtained from the direct comparison of mean photometry-based redshift estimates with spectroscopic redshifts, serving as an additional validation. The $\mu$ value corresponds to $1.6\sigma$, indicating a relatively small effect on the inferred probability distributions that does not compromise their quality. This small offset in $\mu$ may also reflect asymmetries in the non-Gaussian probability distributions.

\section{Implications for the inference of galaxy properties}

The latent space representation described in this study can be used for the inference of galaxy properties, primarily galaxy redshift, which is a key parameter for cosmological studies. Here we do not attempt to fine-tune the network to achieve the best possible performance for the redshift estimate, as our main goal is to generalize the inference of the principal physical parameters encoded in the latent space, which are constrained by spectroscopic information.

Our performance for inferring the redshift is comparable to that of Bayesian Photometric Redshifts~\citep[BPZ;][]{2000ApJ...536..571B, 2004ApJS..150....1B}, reaching $\Delta z / (1 + z) \sim 0.05$ on datasets similar to HSC-SSP in terms of filter set. More recent state-of-the-art photo-$z$ methods, such as DEmP~\citep{2014ApJ...792..102H} and NNPZ~\citep{2009A&A...500..981C}, typically outperform our approach. This difference likely results from several factors. These methods rely on comparisons with empirical photometric datasets obtained with the same instrument, filter set, and depth, and containing spectroscopic redshifts. The redshift inference is performed by identifying galaxies with photometric properties most similar to those of objects with known spectroscopic redshifts (i.e., nearest-neighbor approaches). Template-fitting approaches, such as BPZ, LePhare~\citep{2011ascl.soft08009A}, or the more recent Mizuki~\citep{2013PASJ...65...17T}, generally show slightly worse performance than nearest-neighbor methods. This is often attributed to systematic uncertainties in the templates used for modeling.

However, both approaches have intrinsic limitations. For nearest-neighbor methods, a key weakness is a bias introduced by the empirical spectroscopic sample, which is itself subject to observational selection effects. For example, at higher redshift, $z \sim 1$, the presence of strong emission lines increases the probability of obtaining reliable spectroscopic redshifts, biasing the training sample toward galaxies with active star formation. Another limitation is the difficulty of transferring such methods to new datasets, as this requires constructing new empirical spectroscopic samples, which may not always be feasible due to limited spectroscopic coverage.

Template-fitting methods, on the other hand, are limited by systematic errors in the templates, including mismatches between modeled and real spectral shapes, or insufficient coverage of parameter space. Nevertheless, template fitting allows smoother transfer to new datasets and provides more homogeneous performance, largely independent of the completeness of the spectroscopic sample. One should also mention that in contrast to traditional template-fitting codes, we do not explicitly parametrize total stellar mass or star-formation rate. Instead, we directly infer the parameters of the star-formation history, from which quantities such as stellar mass and SFR can subsequently be derived.

The use of latent space representations for the inference of galaxy properties, including redshift, allows one to combine the advantages of both template-fitting and nearest-neighbor approaches. In our multi-modal framework, the latent space is constructed using the spectroscopic modality, which itself is based on spectral templates. Since this stage of latent space formation is performed within a classical VAE regime, with a low-dimensional latent space and a limited number of perceptrons, both the encoder and decoder learn the most informative features of galaxy spectra.

Together with a robust encoder for photometric measurements, this setup effectively reproduces the philosophy of template fitting, but in a probabilistic way. Such a formulation ensures sufficient generalization of the model and mitigates some of the limitations typical for nearest-neighbor methods, such an absence of the information about spectral shapes of galaxy SED and sensitivity to the sample selection effects. At the same time, the use of a relatively small number of weights, smooth activation functions, and KL-term regularization enhances the stability of the network: small changes in the input data result only in small changes in the output. This behavior resembles interpolation among nearest neighbors (see Appendix~\ref{sec:ls_prox}), as the training process explicitly optimizes the weights to achieve the best reconstruction performance on the training data points.

A potential weakness of template fitting in this context could be addressed by using real spectroscopic observations from surveys such as the SDSS, DESI, and 4MOST into the training set. However, constructing the latent space directly from real spectroscopic data may introduce biases related to the data reduction artifacts, such as imperfect sky subtraction or telluric correction, which could be learned by the network. An additional complication arises from aperture effects: spectroscopic observations are obtained within small apertures, which would require the use of aperture-matched photometry rather than integrated magnitudes.

Moreover, these inferred properties provide additional information that can be incorporated into cosmological analyses. For example, the mean stellar population age should not significantly exceed the age of the Universe. This physical prior can be used to constrain cosmological parameters such as $\Omega_m$, thereby helping to break degeneracies in cosmological parameter estimation (Appendix~\ref{sec:tz}).

\section{Latent space representation of astronomical data: multi-modal approach in the era of large surveys}

Over the last decade, latent space representations of astronomical data have become a valuable source of information about astrophysical objects. They are widely used for object classification~\citep{2025arXiv251211982K}, inference of physical parameters~\citep{2022PASP..134d4502Y}, and anomaly detection~\citep{2024arXiv240813561H, 2026MNRAS.tmp...25N}, among other applications. A key advantage of the VAE approach compared to classical autoencoders (AE) is the possibility of probabilistic inference, which enables a more rigorous treatment of uncertainties in ill-posed problems such as deconvolution and object deblending~\citep{2021MNRAS.500..531A, 2025A&A...700A.129B}.

The diversity of available data sources, spectra of different wavelength ranges, imaging observations, time-series data and etc., often sharing a common physical origin, naturally motivates multi-modal analysis. Combining these modalities can help break degeneracies and provide more precise estimates of galaxy properties~\citep{2024MNRAS.531.4990P, 2025arXiv251017960P}.

In this study, we constructed a common latent space within a multi-modal framework. Although the latent space is built solely from the spectroscopic modality, it fully includes the information required for the photometric modality. In the case where photometric bands are entirely covered by the spectral wavelength range, photometric measurements can be derived from spectra via a linear transformation involving only the filter transmission curves. Therefore, the latent space formed from spectra implicitly contains the information necessary to reconstruct photometry.

While constructing the latent space, we aimed to achieve the minimum possible dimensionality -- a strategy typical for VAE models, where compression factors of several tens or even up to one hundred are often targeted~\citep{2026MNRAS.tmp...25N}. However, the compression factor alone does not fully characterize the learning quality. A lower compression factor may be compensated by increased uncertainty in the latent space distributions, i.e. each element alone becomes less informative and smooth, but the precision and generalization is the same thanks to the larger number of elements. For instance, low loss values can be achieved by reducing the weight of the KL term ($\beta_{KL}$), which increases the uncertainty of the inferred distributions and may undesirably propagate into subsequent probabilistic analyses.

Another way to achieve a higher compression factor is to employ more complex network architectures with a larger number of layers or perceptrons, thereby increasing non-linearity to compensate for the reduced number of latent parameters. For example, in~\citet{2026MNRAS.tmp...25N}, a compression factor of 100 for DESI spectra was achieved using layers containing hundreds of perceptrons. While such an approach can perform well when training, validation, and test datasets are homogeneous (e.g., obtained with the same instrument and for similar object types), it is less suitable in our case. Because our training is based on simulated/synthetic spectra, increasing the number of perceptrons would likely not improve performance and could instead enhance overfitting to features specific to the synthetic training set.

An ultimate way for the multi-modal analysis of the large survey data is the use of the Foundation Model (FM) architecture, which can be used to build a common context for different data such as spectra from different telescope, images, time series data etc. The idea of the inference in the FM is similar to that of VAE, which allows for the computationally cheap performance when inferring on the data. In general, this approach has proven to be efficient~\citep{2024MNRAS.531.4990P, 2025arXiv251017960P, 2025A&A...703A.217L, euclid_desi_dr1_q1}.
However, unlike for VAE the training of such model requires huge computational resources and time, which makes any changes in such model quite costly. This complexity limits the possibility of the transfer to the data of the same modality but obtained with different instrument under different conditions. However, for the VAE in this study the transfer to another data would require the retraining only of a small part, which encodes the data into the latent space.

\section{Conclusions}

In this study, we have demonstrated the efficiency of constructing a common latent space for different modalities of astronomical data and performing their joint analysis using variational auto-encoders. Even though the latent space was built solely from template spectra and the photometric decoder was trained only on mock photometric data, the resulting model achieved a high level of performance when applied to observations from the HSC-SSP.

Our results show that such a multi-modal analysis enables improved inference of galaxy properties while relying on relatively compact network architectures. By embedding spectroscopic information into the latent space and linking it to photometric measurements, the model effectively combines physical interpretability with computational efficiency.

At the same time, the proposed architecture allows for smooth adaptation to data from different instruments and surveys. In the case of changes in filter bandpasses, only a single component, the photometric decoder, needs to be retrained, while the rest of the network can remain unchanged. This retraining is computationally cheap, taking less than 1 minute on the hardware discusses above in Sec.~\ref{sec:train} compared to 15 minutes needed for the training of the all network components, with the majority of this time needed for the training of the spectral module (due to larger vectors). This modularity significantly simplifies transfer to new observational datasets.

When properly fine-tuned to specific input data, this approach can provide reliable probability distributions for galaxy parameters, enabling precise statistical analyses of large galaxy samples in a cosmological context. We also demonstrate how a common latent space can capture physical correlations between galaxy spectra and colors. This lays the foundation for a probabilistic multimodal framework combining imaging and spectroscopy, using morphological information to better constrain galaxy properties, including redshift.

\begin{acknowledgements}
This paper has undergone internal review in the LSST Dark Energy Science Collaboration. The authors would like to thank the internal reviewers, Michel Aguena and Biswajit Biswas. Their comments, feedback, and suggestions helped to substantially improve the paper, and therefore they were invited as coauthors.
The project was supported by ANR-24-CE31-2896. KG led the project, wrote the code, trained the neural networks, performed the analysis, and wrote the initial draft of the paper. CR, EA served as the main supervisors of the project, reviewed the results, and provided feedback on the draft and edited it. AB contributed to the editing of the manuscript and CyRo co-supervised the project.
The DESC acknowledges ongoing support from the Institut National de 
Physique Nucl\'eaire et de Physique des Particules in France; the 
Science \& Technology Facilities Council in the United Kingdom; and the
Department of Energy and the LSST Discovery Alliance
in the United States.  DESC uses resources of the IN2P3 
Computing Center (CC-IN2P3--Lyon/Villeurbanne - France) funded by the 
Centre National de la Recherche Scientifique; the National Energy 
Research Scientific Computing Center, a DOE Office of Science User 
Facility supported by the Office of Science of the U.S.\ Department of
Energy under Contract No.\ DE-AC02-05CH11231; STFC DiRAC HPC Facilities, 
funded by UK BEIS National E-infrastructure capital grants; and the UK 
particle physics grid, supported by the GridPP Collaboration.  This 
work was performed in part under DOE Contract DE-AC02-76SF00515.
\end{acknowledgements}

\bibliographystyle{aa}
\bibliography{MMVAE_photoz_ref}

\begin{appendix}

\section{Effect of the spectroscopic modality}
\label{app:test_specmod}

\begin{figure}
    \includegraphics[width=\hsize]{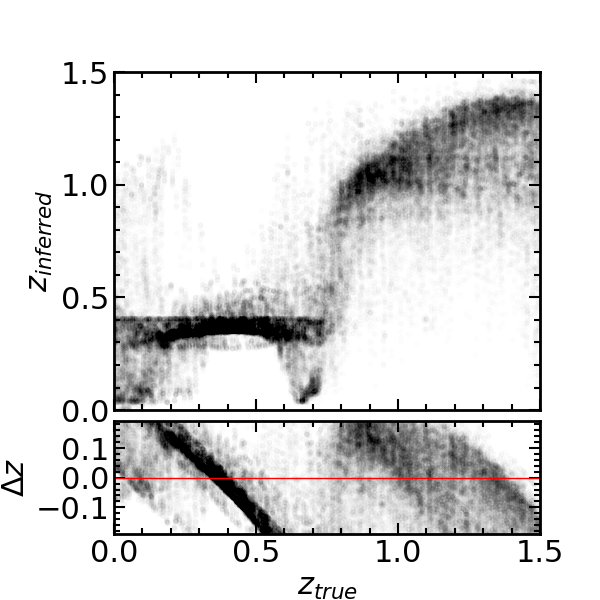}
    \caption{Example of the network behavior on the training set} illustrating the failure of direct training using only a photometric encoder and a parametric decoder, without using spectroscopic information as a basis of the latent space.
    \label{fig:zqual_test}
\end{figure}

To quantify the impact of including the spectroscopic modality, we performed an additional training run using a simplified network configuration consisting only of a photometric encoder and a parametric decoder. The architecture of these components, including the number, order, and dimensionality of the layers, as well as the number of training epochs and batch size, was kept identical to that of the corresponding components in our full network. The results, shown in Fig.~\ref{fig:zqual_test}, demonstrate that direct training of this reduced configuration is ineffective: the inferred redshifts show significant discrepancies with the true values. This indicates that, for the specific network architecture adopted here, spectral information is essential for reliable reconstruction of galaxy properties. In particular, photometric data alone are insufficient to constrain these properties with the required accuracy when using the photometric encoder and parametric decoder configuration described above.

This result does not imply that galaxy properties cannot be inferred from photometry alone. Such an approach is possible with alternative architectures, typically involving a larger number of neurons and therefore more degrees of freedom during training, as demonstrated, for example, by ANNz~\citep{2025JCAP...01..097P}. However, these methods are generally trained on a subsample representative of the data to which the network will subsequently be applied, making their methodology closer to that of nearest-neighbor approaches.

\section{Proximity in the latent space}
\label{sec:ls_prox}
\begin{figure}
    \centering
    \includegraphics[width=\hsize]{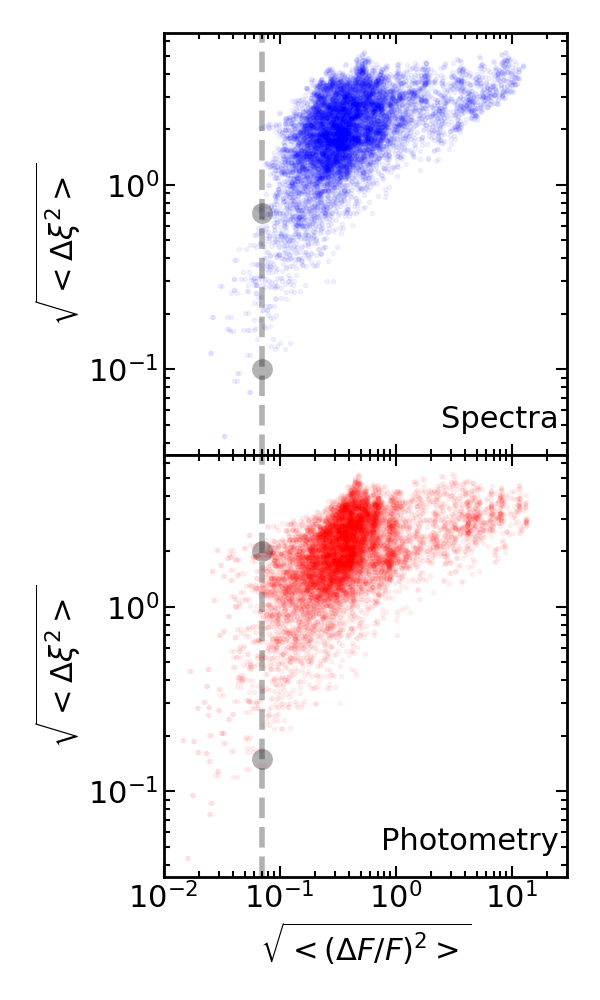}
    \caption{Comparison of the proximity in the latent space and in the space of the input data vectors. Square root of the mean squared displacement of galaxies in the latent space $\sqrt{<\Delta \xi^2>}$, which we consider as a proxy for a distance in the latent space, as a function of the displacement in the input fluxes $\sqrt{<(\Delta F /F)^2>}$, which we consider as a proxy for a distance in the input modality (either spectroscopic or photometric), shown for the spectroscopic modality (top panel) and the photometric modality (bottom panel). With the grey circles we show the range of the distances in the latent space for the mean squared distance of $\sqrt{<(\Delta F /F)^2>} = 0.07$ for spectroscopic modality, where a clear correlation can be observed, and for a photometric modality, which does not show such a strong correlation.
    }
    \label{fig:dLS_dF}
\end{figure}

In Fig.~\ref{fig:dLS_dF}, we present the square root of the mean deviation of all latent-space components as a function of the corresponding metric for relative flux differences in spectral and photometric measurements. For these values we used the following expressions: 
\begin{equation}
    \sqrt{<(\Delta F /F)^2>} = \sqrt{\frac{1}{n}\sum_{i = 1}^n{\left(\frac{F_i - F_{0, i}}{F_{0, i}}\right)^2}}
\end{equation}
\begin{equation}
   \sqrt{<\Delta \xi^2>} = \sqrt{\frac{1}{M}\sum_{i = 1}^M{\left(\xi_i - \xi_{0, i}\right)^2}}
\end{equation}

where $F_i$  and $F_{0, i}$ are the fluxes in a $i$-th band (resp. bin) of a photometric (resp. spectroscopic) vector of the target and reference points respectively. $\xi_i$ and $\xi_{0, i}$ are the $i$-th elements of the latent space of the target and reference points respectively. $M$ and $n$ are dimensionalities of the latent space and input vectors respectively.

This relation reveals a clear correlation between distances in flux space and in latent space: galaxies with similar spectroscopic or photometric measurements can also be located close to each other in the latent representation. This behavior indicates that the latent space encodes physically meaningful information. The test also demonstrates that the most densely populated regions do not correspond to multiple folds in the mapping, and that the latent distributions remain well-behaved due to continuity.

A deeper analysis reveals that for the spectroscopic modality the relation exhibits two branches with different slopes. At small separations in both input and latent space (e.g. where $\sqrt{<(\Delta F /F)^2>}$ below 0.1), the slope is steeper, whereas at larger input differences the correlation with latent-space distance becomes weaker. In contrast, the photometric modality shows different behavior at small distances: small changes in the input data do not necessarily translate into proportionally small shifts in the latent space, as they do for the spectral modality. For example, for the photometric modality a relatively small change of 0.07 in $\sqrt{<(\Delta F /F)^2>}$ may lead to a change in $\sqrt{<\Delta \xi^2>}$ from 0.15 to 2 (Fig.~\ref{fig:dLS_dF}). At the same time, highest edge of this range, $\sqrt{<\Delta \xi^2>} \approx 3$, corresponds to much wider possibilities, which e.g. include $\sqrt{<(\Delta F /F)^2>} = 10$, i.e., a hundred times larger flux difference. The same manipulations for the spectroscopic modality end with $\sqrt{<(\Delta F /F)^2>} = 0.3$, which demonstrates more unambiguous correspondence between data and latent spaces.

We conclude that the validation on the mock dataset confirms that the network has been trained effectively and has learned the relevant features associated with galaxy properties, particularly redshift. However, strong performance on mock data does not guarantee comparable results on real observations. To assess generalization, the network must be validated on the real data from astronomical surveys. Ultimately, performance on real data will depend more strongly on the quality of the adopted stellar population models and assumptions about the star-formation history than on the specific architecture of the encoders and decoders, which we have already shown to be sufficient for robust performance on photometric measurements.

\section{Validation of the derived probability distributions}
\label{app:distr_val}
Validating the inferred probability distribution functions (PDFs) for both the mock set and real observations is inherently challenging, as a definitive ground-truth PDF is not available. In photometric modeling based on template sets, the resulting PDFs often incorporate systematic uncertainties associated with those templates. Similarly, in nearest-neighbor approaches, the PDFs reflect properties of the reference sample, including its selection function.

At a minimum, a reliable inferred PDF should assign high probability density to the true parameter values. Only under this condition model performance can be meaningfully characterized through the scatter of residuals in the estimated parameters.

To assess this, we analyze how the distance between the true value and the closest point drawn from the sampled distribution behaves as a function of the number of samples. For well-calibrated PDFs, this distance should decrease rapidly as the number of samples increases. In contrast, if the PDF fails to adequately cover the true value, the distance will approach a nonzero asymptotic limit.

\begin{figure}
    \centering
    \includegraphics[width=\hsize]{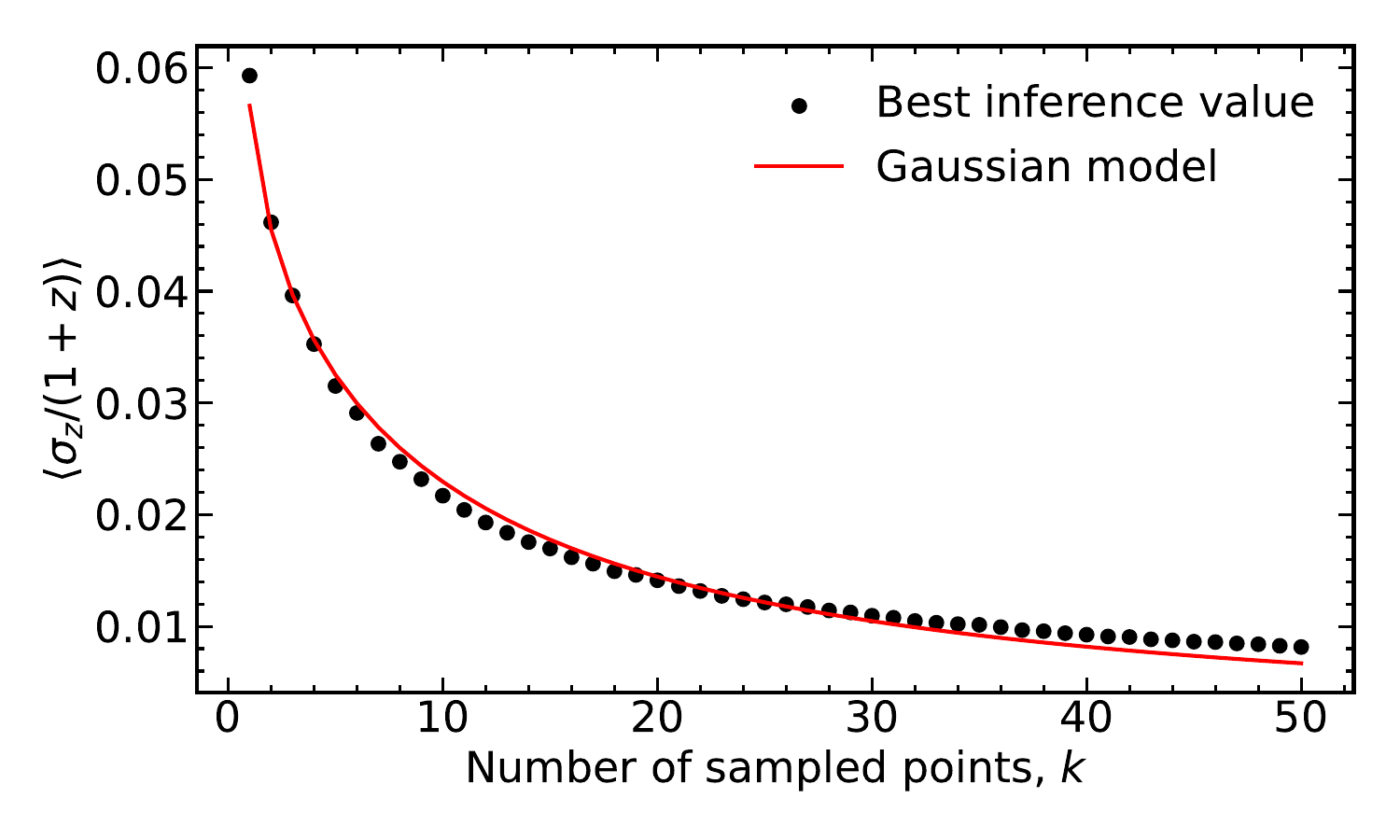}
    \caption{The results of the analysis of inferred distributions for $z$. Standard deviation of the closest sampled redshift (relative to the spectroscopic value) as a function of the number of samplings ($k$). The red line indicates the best-fit model assuming Gaussian distributions of the inferred redshifts. A slight mismatch with the model is attributed to the non-Gaussian nature of the inferred redshift probability distributions. The best-fit value of $\sigma$ close to that one estimated directly from a scatter of residuals for $z$ and the absence of a strong model mismatch highlights the reliability of the derived probability distributions. }
    \label{fig:dz_k}
\end{figure}

We validate (Fig.~\ref{fig:dz_k}) the inferred distributions by comparing the observed behavior of $\sigma(k)$ with the theoretical expectation for Gaussian distributions. The derivation of this theoretical relationship is outlined below.

Let $X_1$,..,$X_k$ be independent samples from $X$ following $N(\mu, \sigma^2)$, and define $Y$ value as a closest to 0 such that $Y = \min_{1 \le i \le k} |X_i|$.
In the general case, the probability density that the point $Y$ lying at a distance $x$ from zero is given by:

\begin{equation}
    f_Y(x) = k\,f_{|X|}(x)\,(1 - F_{|X|}(x))^{k - 1}
\end{equation}
where $f_{|X|}(x)$ is a probability distribution function of $X$. It can be expressed through $f_X$ as $f_{|X|}(x)=f_X(x)+f_X(-x)$ for $x\ge0$. $F_{|X|}(x)$ is a cumulative distribution function of $|X|$ and can be expressed through $F_X$ as $F_{|X|}(x)=F_X(x)-F_X(-x)$ for $x\ge0$.
The first and a second moments of this distribution can be written in the following form:

\begin{equation}
    \begin{split}
\mathop{\mathbb{E}}[Y] &= k \int_0^{\infty}{ x\,(f_X(x) - f_X(-x)) (1 - F_{|X|}(x))^{k - 1} \mathrm{d}\, x }  \\ 
\mathop{\mathbb{E}}[Y^2] &= k \int_0^{\infty}{ x^2\, (f_X(x) + f_X(-x)) (1 - F_{|X|}(x))^{k - 1} \mathrm{d}\, x }
    \end{split}
\end{equation}

In a case of $N(\mu, \sigma^2)$:
\begin{equation}
    \begin{split}
\mathbb{E}[Y] &=\frac{k}{\sigma\sqrt{2\pi}} \int_0^{\infty} x\,\left(e^{-\frac{(x-\mu)^2}{2\sigma^2}}-e^{-\frac{(x+\mu)^2}{2\sigma^2}}\right) \\ &\left[1-\frac12\left(\mathrm{erf}\!\left(\frac{x-\mu}{\sigma\sqrt{2}}\right)+\mathrm{erf}\!\left(\frac{x+\mu}{\sigma\sqrt{2}}\right)\right)\right]^{k-1}dx \\ 
\mathbb{E}[Y^2] &=\frac{k}{\sigma\sqrt{2\pi}} \int_0^{\infty} x^2\,\left(e^{-\frac{(x-\mu)^2}{2\sigma^2}}+e^{-\frac{(x+\mu)^2}{2\sigma^2}}\right) \\ &\left[1-\frac12\left(\mathrm{erf}\!\left(\frac{x-\mu}{\sigma\sqrt{2}}\right)+\mathrm{erf}\!\left(\frac{x+\mu}{\sigma\sqrt{2}}\right)\right)\right]^{k-1}dx
    \end{split}
\end{equation}

These two expressions allow one to estimate $\sigma_{|x|}(k) = \sqrt{\mathbb{E}[Y^2] - \mathbb{E}[Y]^2}$.

On Fig.~\ref{fig:dz_k} we demonstrate the results of the comparison of obtained $\sigma_{|x|}(k)$ and a theoretical curve for gaussian distributions, which was obtained from a least-squares fit to the data points using \texttt{lmfit} with the Levenberg–Marquardt minimization method.

\section{Latent space distributions for different modalities}
As discussed in Sec.~\ref{sec:net_arch}, only the latent-space distributions of the spectroscopic modality are constrained to follow a Gaussian distribution. In contrast, the corresponding photometric latent distributions are not explicitly regularized. Since the shared latent space is defined by the spectroscopic modality, the photometric distributions are not expected to be Gaussian and may instead exhibit complex, multimodal structures. To account for this, as described in Sec.~\ref{sec:net_arch} we employ Monte Carlo Dropout (MCD) in the photometric decoder, allowing it to better capture the uncertainty associated with these non-Gaussian latent representations.

\begin{figure*}
    \centering
    \includegraphics[width=\hsize]{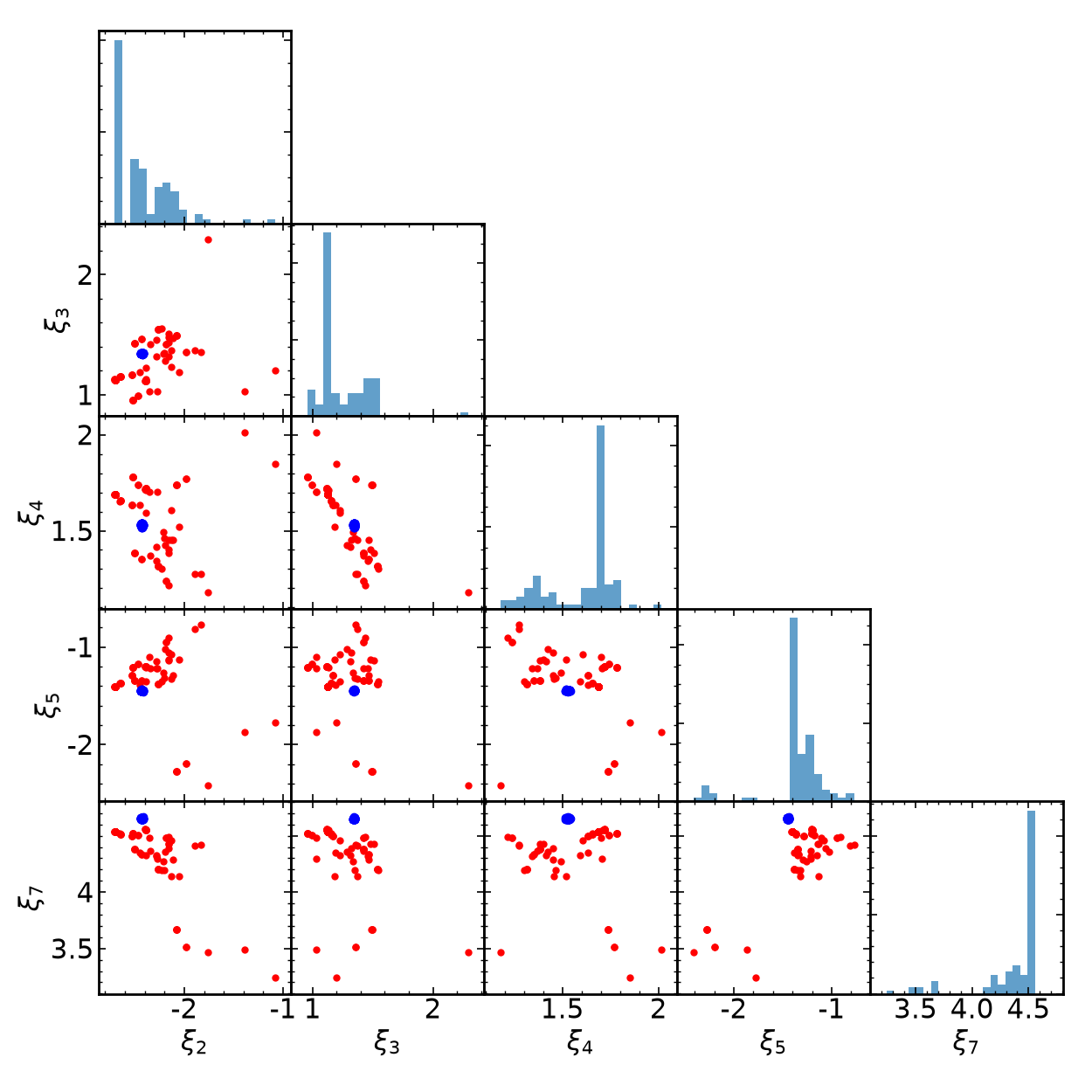}
    \caption{Sampled latent-space distributions for a single object from the mock dataset, shown for the spectroscopic (blue) and photometric (red) modalities. The figure presents a subset of latent-space dimensions, with the corresponding one-dimensional distributions along each dimension shown on the diagonal.}
    \label{fig:ls_distr_exmpl}
\end{figure*}

Fig.~\ref{fig:ls_distr_exmpl} shows sampled latent-space distributions for the spectroscopic and photometric modalities of a single object from the mock dataset, projected onto a subset of the latent coordinates. The distribution corresponding to the spectroscopic modality is highly compact, with a scatter that is barely visible compared to that of the photometric modality. This behavior is expected because spectroscopy provides substantially more information than photometry, resulting in tighter constraints on the galaxy properties and, consequently, lower uncertainty in the latent space.

The situation is very different for the photometric modality. As expected, photometric latent-space distributions are substantially broader because this modality provides weaker constraints on galaxy properties than spectroscopy. In addition, these distributions are often far from Gaussian and may even have multiple peaks. For example, the distribution of $\xi_4$ in Fig.~\ref{fig:ls_distr_exmpl} exhibits multiple distinct peaks. This behavior is expected because galaxies with different intrinsic properties can produce very similar broad-band photometric measurements. Consequently, within the latent space defined by the spectroscopic modality, a single photometric observation, even with very small measurement uncertainties (below the percent level), may correspond to several well-separated regions of high probability ("hot spots"), as shown in Fig.~\ref{fig:ls_distr_exmpl}.

\section{Validation of photometry-based stellar population estimates}
\label{sec:stpop}
\begin{figure}
    \centering
    \includegraphics[width=\hsize,trim={0 9mm 0 0},clip]{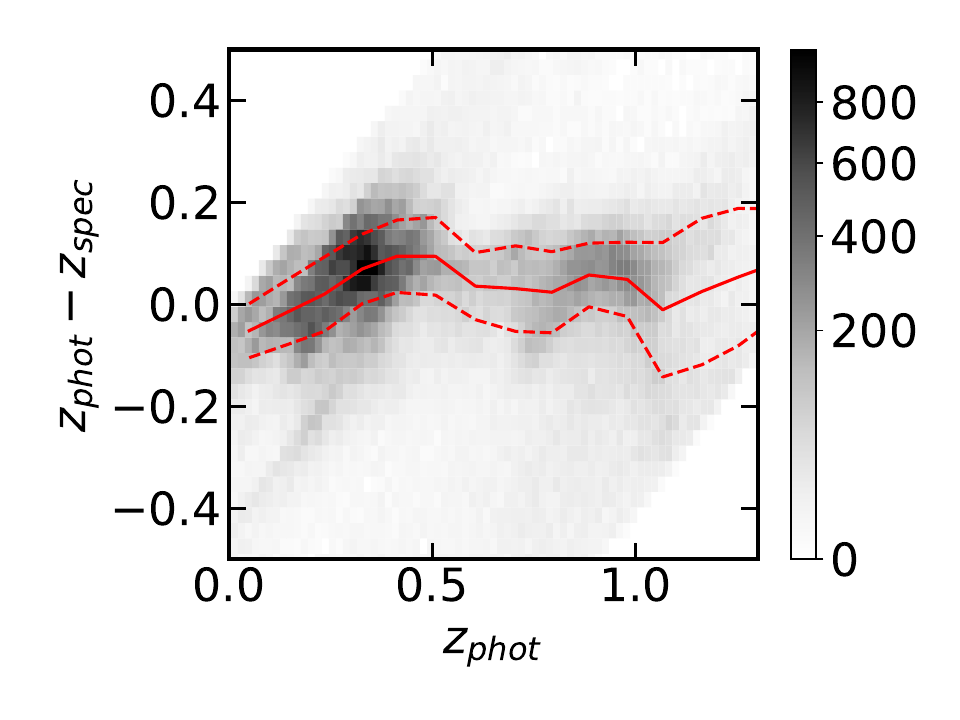}
    \caption{Difference between the mean photometric redshift and the spectroscopic redshift as a function of the first. The mean bias is shown by the red filled line, and the standard deviation is indicated by the red dashed lines.}
    \label{fig:dz_z}
\end{figure}

In Sec.~\ref{sec:perf_train}, we evaluated the performance of our network on the mock dataset. A similar validation using real photometric observations from the HSC-SSP survey complemented with the spectroscopic measurements from DESI, presented in Sec.~\ref{sec:val_general}, demonstrated a performance comparable to that achieved on the mock data. As an additional validation, Fig.~\ref{fig:z_qual_hsc} and Fig.~\ref{fig:dz_z} compare the photometric redshifts predicted by the network with spectroscopic redshifts from DESI. The predicted redshifts exhibit a small systematic offset toward higher values, while the overall scatter remains similar to that measured for the mock sample (Sec.~\ref{sec:val_general}). The vertical structures visible in Fig.~\ref{fig:z_qual_hsc} and inclined structures in Fig.~\ref{fig:dz_z} arise from the DESI target selection function rather than from the network itself.

\begin{figure}
    \centering
    \includegraphics[width=\hsize]{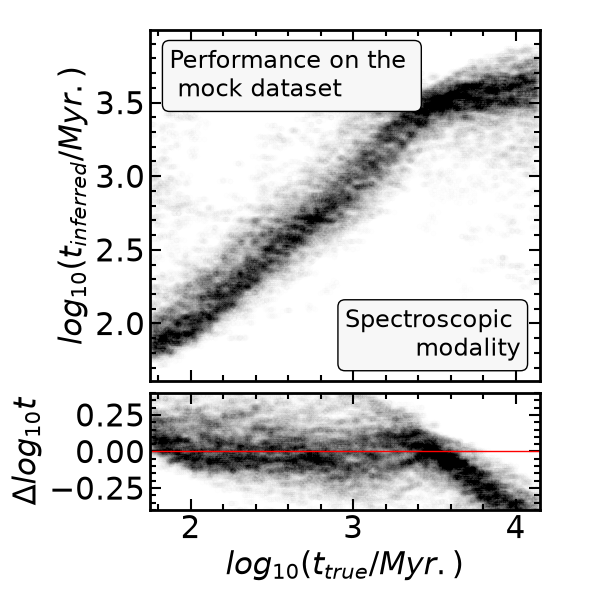}
    \includegraphics[width=\hsize]{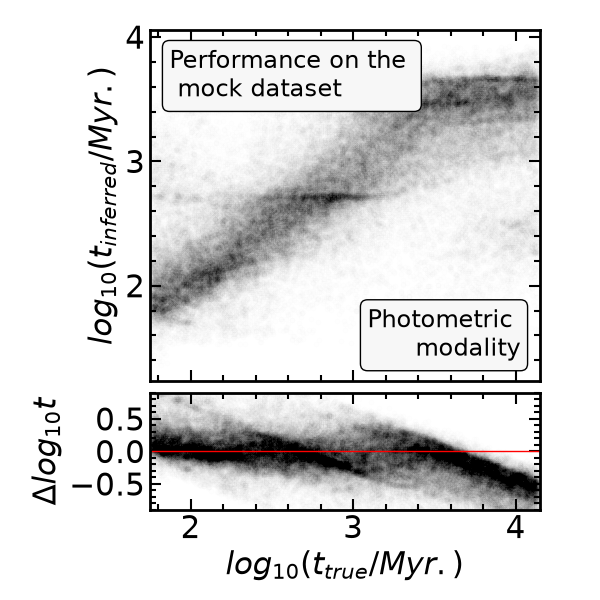}
    \caption{Validation of the network starburst age estimates, $t_{\mathrm{SB}}$ for the mock sample. The figure shows a comparison between the ground-truth values and the inferred $t_{\mathrm{SB}}$ obtained from the latent-space representations derived from mock spectra (top panel) and mock broad-band spectral energy distributions (bottom panel).}
    \label{fig:age_qual_train}
\end{figure}

\begin{figure}
    \centering
    \includegraphics[width=\hsize]{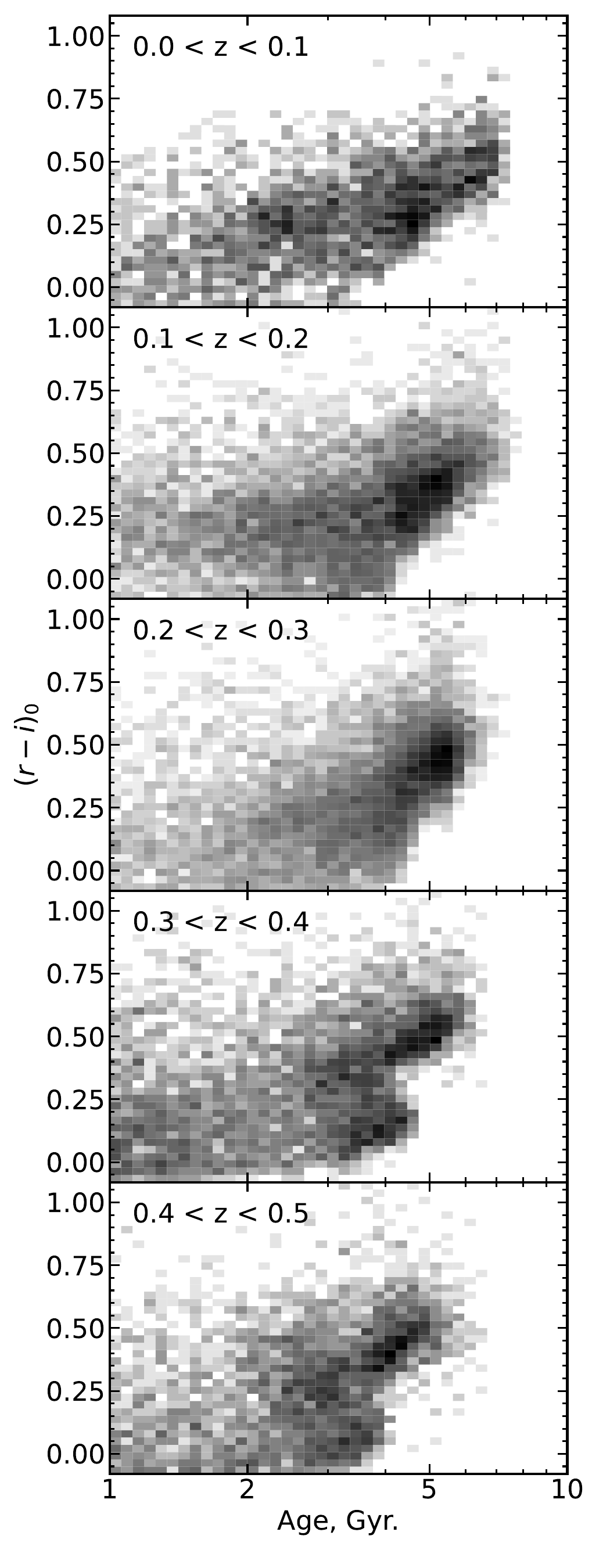}
    \caption{Histogram of the distributions of our estimates of $t_{\mathrm{SB}}$ based on the photometric measurements from HSC-SSP survey and k-corrected restframe colors $(r-i)_0$ for five redshift slices at $0<z<0.5$.
    }
    \label{fig:age_color}
\end{figure}

However, both of the validation procedures described above focused exclusively on redshift estimation. The remaining stellar population parameters were not evaluated because no reliable ground truth is available for them, even when spectroscopic observations exist. In this section, we instead assess the accuracy of the estimated starburst age, $t_{\mathrm{SB}}$. We do not consider metallicity, as broad-band optical photometry alone provides only weak constraints on this parameter and is generally insufficient to disentangle metallicity effects.

Fig.~\ref{fig:age_qual_train} compares the estimated starburst ages, $t_{\mathrm{SB}}$, with the true values used to generate the mock dataset. As for the redshift, the estimated $t_{\mathrm{SB}}$ value is computed as the mean of the distribution obtained by sampling the latent space. Both the spectroscopic and photometric modalities recover the true $t_{\mathrm{SB}}$ accurately up to $t_{\mathrm{SB}} \approx 7,\mathrm{Gyr}$. Beyond this point, the predicted ages saturate at approximately $7\,\mathrm{Gyr}$. This behavior is driven by the stellar population models: for old stellar populations, the differences between model spectra become increasingly small, particularly at low spectral resolution or sampling. As a result, these spectral variations are no longer sufficiently distinct for the spectroscopic encoder to reliably discriminate between different ages, leading to the observed saturation.

As mentioned above, unlike redshift, the estimated starburst age cannot be directly validated using real observations, even for galaxies with available spectroscopy. Such a comparison is complicated by aperture effects and by systematic differences introduced by the stellar population models used to analyze the spectroscopic data. These factors make it difficult to define a reliable ground truth for the stellar population age and therefore prevent a meaningful one-to-one validation using the HSC--DESI cross-matched sample. Instead, by applying the network to the full HSC galaxy sample rather than only to galaxies with DESI spectroscopy, we can perform a qualitative assessment of the inferred ages by examining their relationship with other observable galaxy properties.

In general, the integrated optical color of a galaxy is expected to correlate with the average age of its stellar population: older galaxies are typically redder than younger ones. Fig.~\ref{fig:age_color} shows the rest-frame, $k$-corrected color, $(r-i)_0$, as a function of the photometrically inferred starburst age, $t_{\mathrm{SB}}$, for five redshift slices spanning $0 < z < 0.5$. In every redshift slice, the red-sequence galaxies, which form the densest concentration around $(r-i)_0 \approx 0.50$, are assigned the largest $t_{\mathrm{SB}}$ values. In contrast, bluer galaxies, the majority of which are star-forming, are predominantly associated with younger stellar populations and therefore lower $t_{\mathrm{SB}}$ estimates. Overall, the inferred ages exhibit the expected trends and correlate with galaxy colors in a physically consistent manner, providing qualitative support for the reliability of the photometric age estimates.

\subsection{$t_{\mathrm{SB}}$ distributions at different redshifts}
\label{sec:tz}
Fig.~\ref{fig:age_color} reveals an additional trend: the inferred ages of the oldest stellar populations decrease with increasing redshift. This behavior is expected due to the fundamental constraint imposed by the finite age of the Universe, which limits the maximum possible age of any stellar population at a given redshift. Consequently, even quenched and passive galaxies observed at higher redshifts must contain younger stellar populations compared to their low-redshift counterparts. Therefore, the observed evolution of the maximum inferred $t_{\mathrm{SB}}$ values with redshift is consistent with the expected cosmic evolution of stellar populations.

\begin{figure}
    \centering
    \includegraphics[width=\hsize]{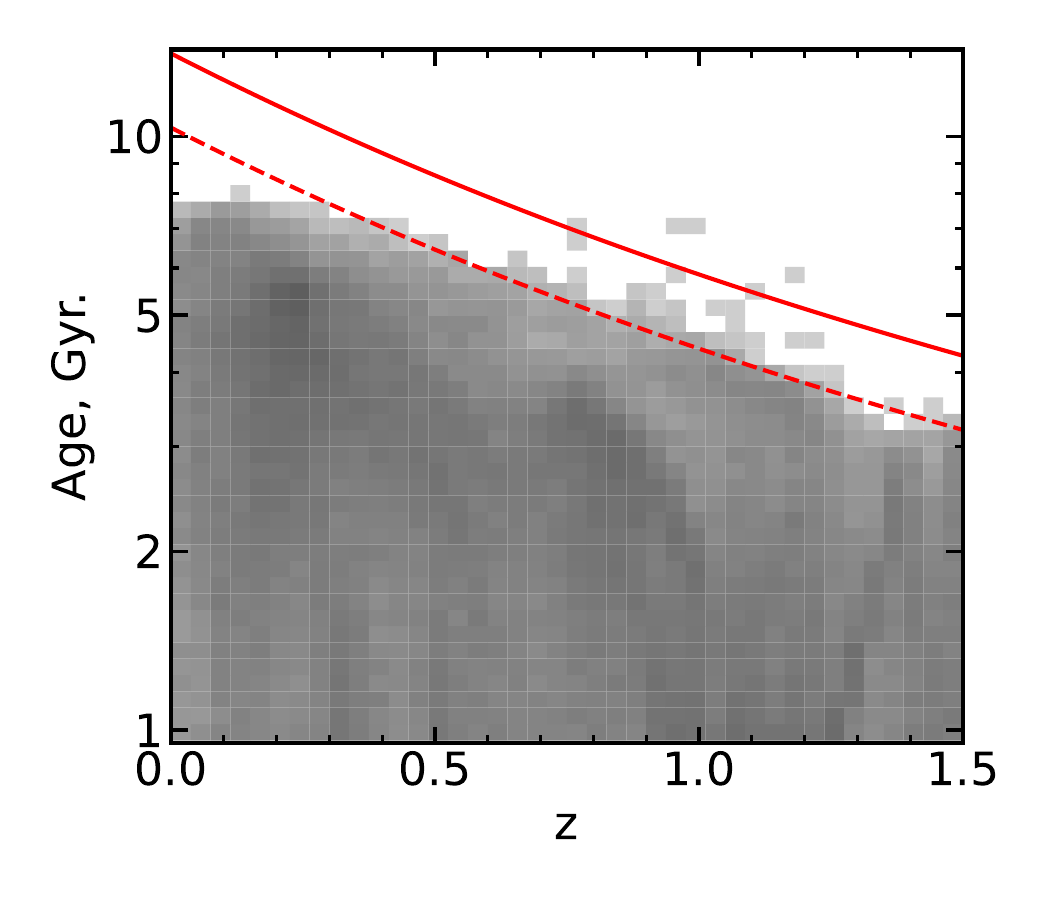}
    \caption{Distribution of the photometrically inferred $t_{\mathrm{SB}}$ and redshift for 45 million objects from the HSC-SSP survey. The red line shows the age of the Universe, $t(z)$, as a function of redshift, while the dashed red line represents $0.75 \times t(z)$, an empirical scaling that provides the best approximation to the maximum inferred stellar ages at different epochs. The use of this scaling factor accounts for possible systematic differences between the adopted star formation history parameterization and the true star formation histories of galaxies.
    }
    \label{fig:age_z}
\end{figure}

Fig.~\ref{fig:age_z} shows the two-dimensional distribution of redshift and photometrically inferred $t_{\mathrm{SB}}$ values. By using the full photometric sample, we are able to trace this distribution out to $z \sim 1.5$, which would not be possible using only the spectroscopic sample. The distribution exhibits the expected decrease in the maximum inferred stellar population ages with increasing redshift, reflecting the upper limit imposed by the age of the Universe at a given redshift, $t(z)$.

However, the maximum values of $t_{\mathrm{SB}}$ do not reach the theoretical limit set by $t(z)$ (shown by the red line in Fig.~\ref{fig:age_z}) and they are typically lower. Several factors may contribute to this difference. The most likely explanation is related to the adopted star formation history (SFH) parameterization, which may introduce systematic deviations from the true SFH of galaxies. In addition, $t_{\mathrm{SB}}$ represents the characteristic age of the starburst component and should not be interpreted as the age of the youngest stars in the galaxy. These systematic effects can be quantified and calibrated independently using, e.g. cosmological simulations that include realistic galaxy evolution and the same SFH parameterization adopted in this work.

In Fig.~\ref{fig:age_z}, we also show $0.75 \times t(z)$ with a dashed red line, which provides a good approximation to the maximum inferred $t_{\mathrm{SB}}$ values in each redshift bin. The very presence of this trend and maximal $t_{\mathrm{SB}}$ values systematically lower than $t(z)$ support the validity of the inferred ages, as no explicit constraint linking $t_{\mathrm{SB}}$ to redshift was imposed during the inference. Moreover, the training procedure did not include any prior enforcing the upper limit set by the age of the Universe at a given redshift.

These results also demonstrate the potential of large photometric surveys to probe cosmic evolution through statistical measurements of galaxy populations. While the properties of individual galaxies cannot directly provide cosmological constraints, the distribution of inferred stellar population ages across a large sample can trace the evolution of the maximum stellar ages with redshift. In principle, this information can be used to constrain the cosmic age-redshift relation, $t(z)$, and consequently the cosmological parameters that determine it, such as $H_0$ and $\Omega_m$. Although constraints derived from this approach alone would be significantly weaker than those obtained with dedicated cosmological probes, they could provide complementary information and help break degeneracies between cosmological parameters when combined with other wide-field survey measurements.

\end{appendix}

\end{document}